\documentclass[natbib,amssymb]{aastex701}

\begin{document}

\title{Galactic sources of millimeter emission: opportunities for wide-field surveys}

\author[orcid=0000-0003-0976-4755,sname='Maccarone']{Thomas J. Maccarone}
\affiliation{Department of Physics \& Astronomy, Texas Tech University, Box 41051, Lubbock TX 79409-1051}
\email[show]{thomas.maccarone@ttu.edu}  

\author[]{Elias Aydi}\affiliation{Department of Physics \& Astronomy, Texas Tech University, Box 41051, Lubbock TX 79409-1051}
\email[]{eaydi@ttu.edu}

\author[0000-0002-8400-3705]{Laura Chomiuk}{\affiliation{Center for Data Intensive and Time Domain Astronomy, Department of Physics and Astronomy, Michigan State University, East Lansing, MI 48824, USA}}
\email[]{chomiuk@pa.msu.edu}

\author[orcid=0000-0001-8704-1822]{Barnali Das}
\affiliation{National Centre for Radio Astrophysics, Tata Institute of Fundamental Research, Pune University Campus, Pune-411007, India
}
\email[]{dbarnali05@gmail.com}

\author[]{Laura N. Driessen}
\affiliation{Sydney Institute for Astronomy, School of Physics, The University of Sydney, New South Wales 2006, Australia}
\email[]{laura.driessen@sydney.edu.au}

\author[orcid=0000-0002-1398-6302]{Siegfried Eggl}
\affiliation{Department of Aerospace Engineering, The Grainger College of Engineering, University of Illinois Urbana-Champaign, Urbana, IL 61801}
\affiliation{Department of Astronomy, University of Illinois Urbana-Champaign, Urbana, IL 61801, USA}
\affiliation{Center for AstroPhysical Surveys, National Center for Supercomputing Applications, University of Illinois Urbana-Champaign, Urbana, IL, 61801, USA}
\email[]{eggl@illinois.edu}

\author[0000-0002-6773-459X]{Doug Johnstone}
\affiliation{NRC Herzberg Astronomy and Astrophysics, 5071 West Saanich Road, Victoria, BC, V9E 2E7, Canada}
\affiliation{Department of Physics and Astronomy, University of Victoria, Victoria, BC, V8P 5C2, Canada}
\email{Douglas.Johnstone@nrc-cnrc.gc.ca}

\author[orcid=0000-0001-7157-6275,gname=\'Agnes,sname=K\'osp\'al]{\'Agnes K\'osp\'al}
\affiliation{Konkoly Observatory, HUN-REN Research Centre for Astronomy and Earth Sciences, MTA Centre of Excellence, Konkoly-Thege Mikl\'os \'ut 15-17, 1121 Budapest, Hungary}
\email[]{kospal.agnes@csfk.org}

\author[]{Roland Kothes}\affiliation{Dominion Radio Astrophysical Observatory, Herzberg Astronomy and Astrophysics, National Research Council Canada, 717 White Lake Road, Kaleden, BC V0H 1K0, Canada}
\email[]{Roland.Kothes@nrc-cnrc.gc.ca}

\author[orcid=0000-0001-7891-8143]{Meredith A. MacGregor}
\affiliation{William H. Miller III Department of Physics and Astronomy, Johns Hopkins University, 3400 N. Charles Street, Baltimore, MD 21218, USA}
\email[]{mmacgregor@jhu.edu}

\author[orcid=0000-0002-3728-8082,sname='Matthews']{Lynn D. Matthews}
\affiliation{MIT Haystack Observatory, 99 Millstone Road, Westford, MA 01886}
\email[]{lmatthew@mit.edu}

\author[orcid=0009-0008-6982-2594]{Bhaskar Mondal}
\affiliation{Department of Aerospace Engineering, The Grainger College of Engineering, University of Illinois Urbana-Champaign, Urbana, IL 61801}
\email[]{bmondal3@illinois.edu}

\author[orcid=0000-0001-5643-8421]{Rachel A. Osten}
\altaffiliation{Johns Hopkins University Center for Astrophysical Sciences}
\affiliation{Space Telescope Science Institute}
\email[]{osten@stsci.edu}

\author[orcid=0000-0003-4615-6556]{Ingrid Pelisoli}
\affiliation{Department of Physics, University of Warwick, Gibbet Hill Road, Coventry, CV4 7AL, UK}
\email[]{Ingrid.Pelisoli@warwick.ac.uk}

\author[0000-0002-8043-6909]{Kaustubh Rajwade}\affiliation{Astrophysics, University of Oxford, Denys Wilkinson Building, Keble Road, Oxford OX13RH, UK}
\email[]{kaustubh.rajwade@physics.ox.ac.uk}

\author[orcid=0000-0002-5294-0630]{Paul M. Ricker}
\affiliation{Department of Astronomy, University of Illinois, 1002 W. Green St., Urbana, IL 61801}
\email[]{pmricker@illinois.edu}

\author[orcid=0000-0002-3968-2403,sname='Ridder']{Margaret E. Ridder}
\affiliation{U. S. Naval Research Laboratory, 4555 Overlook Ave SW, Washington, DC 20375}
\email[]{margaret.e.ridder.ctr@us.navy.mil}


\author[0000-0002-5158-243X]{Roberta Paladini}{\affiliation{IPAC, California Institute of Technology, 770 S. Wilson Ave, Pasadena, CA 91125, USA}
\email[]{paladini@ipac.caltech.edu}

\author[orcid=0000-0003-3906-4354]{Alexandra Tetarenko}
\affiliation{Department of Physics and Astronomy, University of Lethbridge, Lethbridge, Alberta, T1K 3M4, Canada}
\email[]{alexandra.tetarenko@uleth.ca}

\author[]{Grazia M. Umana}\affiliation{INAF – Osservatorio Astrofisico di Catania, Via S. Sofia 78, I-95123 Catania, Italy}
\email[]{grazia.umana@inaf.it}

\author[0000-0003-0307-9984]{T.~Eftekhari}{\affiliation{Center for Interdisciplinary Exploration and Research in Astrophysics (CIERA), Northwestern University, 1800 Sherman Avenue, Evanston, IL 60201, USA }}
\email[]{teftekhari@northwestern.edu}

\author[orcid=0000-0002-4973-8896]{Philip Lubin}
\affiliation{Department of Physics, University of California, Santa Barbara, CA 93106}
\email[]{lubin@ucsb.edu}

\author[orcid=0000-0001-6541-9265]{Bruce Partridge}
\affiliation{Haverford College, Haverford PA 19041}
\email[]{bpartrid@haverford.edu}

\author[]{Magaretha Pretorius}\affiliation{South African Astronomical Observatory, P.O. Box 9, Observatory, Cape Town, 7935, South Africa}
\email[]{ retha@saao.ac.za}

\author[0000-0001-7192-3871]{Joaquin Vieira}\affiliation{
Department of Astronomy, University of Illinois Urbana-Champaign, Urbana, IL 61801, USA}
\affiliation{Department of Physics, Grainger College of Engineering, University of Illinois Urbana-Champaign, Urbana, IL 61801, USA}
\affiliation{Center for AstroPhysical Surveys, National Center for Supercomputing Applications, University of Illinois Urbana-Champaign, Urbana, IL, 61801, USA}
\email[]{jvieira@illinois.edu}

\begin{abstract}
Wide-field millimeter band surveys made for measuring the cosmic microwave background (CMB) and discovering clusters of galaxies exhibiting the Sunyaev-Zel'dovich effect have also started to reveal interesting foreground sources of emission.  Future generations of CMB experiments are anticipated to include more coverage of the Galactic Plane than has been achieved in the past.  This white paper contains ideas originally developed as part of the  CMB-S4 Science Book, version 2, about Galactic sources of millimeter emission, both transient and persistent, that could have been expected from its deep-wide survey.  Because much of the same science can still be done with other CMB and wide-field millimeter surveys, and because these ideas are mostly absent from past science cases for such projects, we are publishing this paper as a community resource. 

\end{abstract}



\section{Introduction}
Wide-field time domain surveys open the possibility of discovering new, unexpected phenomena, both through their variability, and through the depth achieved in the summed data over the course of the survey.  In the optical band, the prominence of wide-field time domain surveys has fluctuated over time.  In antiquity, of course, astronomical work was primarily done in the time domain, mapping out the motions of planets and discovering comets.  Patrol surveys on photographic plates produced extensive time domain surveys of the sky for many decades (e.g. \citealt{PWilliams2025}).  As digital detectors replaced photographic plates, the fields of view in optical images shrank dramatically, leading to a lengthy era in which deep static imaging dominated over time domain astronomy.  In recent years, a confluence of factors has led to a renaissance of time domain astronomy -- most of the sky has been imaged to a reasonably good depth, wider field CCDs have started to emerge, and the discoveries of the acceleration of the expansion of the Universe and exoplanets in dedicated time domain projects have led to a growing interest in returning to ultra-wide field time domain optical astronomy (e.g.\citealt{2014Shappee, Bianco2022}).

In the X-ray and gamma-ray bands, wide-field time domain surveys have held an important role starting very early in their histories \citep{1969ApJ...157L.157C, 1976Ap&SS..42..123H}.  These benefitted from the fact that at these bands, transient sources are often among the brightest sources in the sky, so that scanning sky monitors can be very effective at finding transients even if they have relatively poor angular resolution.  They have further benefitted from some imaging techniques, like coded aperture masks \citep{1968ApJ...153L.101D}, which can effectively image large fractions of the sky if the field is sparsely filled, and spark chamber\citep{1972NucIM..98..557D}, pair conversion \citep{1994NIMPA.342..302A} and Compton telescopes \citep{1973NucIM.107..385S}, which work only at very high energy.

At longer wavelengths, on the other hand, we are at the dawn of the first era of real, systematic wide field time domain surveys \citep{2013PASA...30....6M, 2020PASP..132c5001L}.  In the radio band, this has largely been driven by improved computational power that has enabled a variety of different approaches that have greatly increased the grasp of radio telescopes.  Some facilities have increased bandwidth dramatically \citep{2011ApJ...739L...1P}.  Others have adopted systems with large numbers of small antennas and/or focal plane arrays \citep{2013A&A...556A...2V, 2021PASA...38....9H}.  All of this has allowed the transition from an era where nearly all radio transients were found via follow-up of transients seen at other wavelengths to an era where undirected wide-field searches of the sky have turned up a number of interesting new phenomena. 

In the millimeter band, the field of view of any practical interferometers will necessarily be small, but the angular resolution of single dishes can be good enough to enable practical searches for modest brightness point sources.  The largest single dish telescopes are mostly optimized for spectral line observations of relative small fields of view (although this may change in the future with AtLAST -- \citealt{2024ApJ...964..138O}).  Telescopes designed for Cosmic Microwave Background measurements, on the other hand, are also ideal for searching for foreground transient sources.  Large numbers of short scans across the sky with wide-field of view instruments are the most efficient way to build up signal-to-noise on the CMB in a manner that also allows for the best correction of atmospheric systematics.  The same measurements, in turn, can be used to search for transient and variable point sources.

Some early successes have been obtained with CMB facilities that are already operating.  For the most part, these discoveries have been rapid transients from stellar flares and high cadence millimeter-band light curves of active galactic nuclei \citep{Guns2021, 2023eas..conf.1912H}, but also include some discoveries of variability from accreting white dwarfs \citep{2026ApJ...997..133W, 2026arXiv260501022T}.  Additionally, the current and next generations of CMB telescopes are starting to reach arcminute scale angular resolutions.  This also reduces the confusion limit in the Galactic Plane and opens up the field of millimeter astronomy to studies of static stars and nebulae in the Galactic foreground as well.

This article was originally intended to be part of the chapter on transient and variable sources for the second edition of CMB-S4 Science Book.  As the chapter was being finalized, the CMB-S4 project was cancelled because of challenges with infrastructure at the South Pole, and the inability to adapt the design in a practical manner to be done entirely from Chile.  In addition to this article on Galactic sources, there are an article on active galactic nuclei (Hood et al. in prep) an article on extragalactic transients (Eftekhari et al., in prep).  Some topics are covered in more detail than others as a result of this, and the predictions are optimized for what was the expected configuration for CMB-S4.  Many of the science goals here can also be achieved, at least in part, using the Simons Observatory or CCAT-Prime\citep{2023ApJS..264....7C}, and so we believe putting the article into the public domain still serves a valuable purpose, in making public the efforts that have been made to develop the science case for this work, so that when such events are discovered, interpretation may be more straightforward.  At the start of each subsection we denote the authors who contributed most of the work to that subsection.

\section{The planned capabilities of CMB-S4}
(Written by Tom Maccarone, based on information provided largely by Joaquin Vieira)\\

The plan for CMB-S4 most relevant to the transient and variable source work was to provide a ``deep-wide'' survey that would cover about 60\% of the sky every day from Chile, with occasional gaps for maintenance and weather, as well as Sun and Moon avoidance.  In addition, about 3\% of the sky would have had ultra-deep observations made from the South Pole.  The latter received relatively little attention in the Science Book planning, because for most types of transients, wider-but-shallower surveys are more effective that surveys with the same amount of time and field of view on the same sized telescopes that are deeper and narrower.  For the Galactic sources, the deep-wide survey had even greater advantages, because of the ultradeep field's location at very high Galactic latitude.  For a broad overview of CMB-S4, see the original science book \citep{2016arXiv161002743A}.

As this work was written, the daily sensitivity of the survey was planned to be about 10 mJy noise at each of 25,37,92, 149,227 and 286 GHz, separated into about 1.5 hours of 10 minute scans, each of which would be a factor of about 3 times less sensitive than the daily value.  In the most sensitive bands at 92 and 149 GHz, the formal sensitivity limit for CMB-S4 would have been about 0.2 mJy over a 5-year survey, while the confusion limit would have been 1, and 2 mJy respectively, with the 6-meter antennas.  These are values for extragalactic fields; deep in the Galactic Plane, confusion would have been more serious, but as much of the extra confusion will come from extended sources that should not vary, confusion in these bands is not likely to be too serious for variable sources.  The predicted sensitivity of S4 was substantially, but not dramatically, better than that of the Simons Observatory \citep{SOWP2019} -- in fact, the {\it goals} for Simons are slightly better than the {\it requirements} for S4 were planned to be.  Because of this, much of the science discussed here can be done with SO, as well, just with a modestly reduced rate of events and number of objects.  This white paper thus still presents a road map for what Galactic foreground source science could be done with facilities like the Simons Observatory, CCAT-Prime and eventually AtLAST.

\section{Persistent sources}
A variety of classes of stars are persistent, relatively steady emitters in the millimeter band.  To date, these stars have largely been observed through targeted observations.  Samples are thus biased toward classes of sources expected to emit in the millimeter band -- very nearby stars, very luminous stars, stars with disks and/or prenatal envelopes, stars with strong coronal activity, symbiotic stars, and X-ray binaries; additionally, relatively compact non-stellar objects like supernova remnants, planetary nebulae, H~II regions, and pulsar wind nebulae have also attracted significant attention from pointed millimeter facilities (standard references for these classes of objects are all given within the subsections in which they are discussed).  It is likely that these same classes will continue to dominate persistent sources seen in CMB surveys, even as the Galactic Plane is covered, but there may be increases in the number of millimeter sources which are, e.g. highly reddened.  There may also be some surprises.

\subsection{Massive stars (written primarily by Barnali Das and Laura Driessen)}

Massive stars can produce radio emission under a variety of conditions over a wide range of frequencies ($\sim$100s MHz to $\sim$100s GHz) through different emission mechanisms. Despite that, the frequency range above 50 GHz (above the highest VLA band) is much less well explored compared to the lower frequency range. The primary motivation behind observing massive stars at mm-bands has been the estimation of their mass-loss rates, a key quantity for stellar evolution. This is done by detecting their thermal free-free emission, which has a dependence on density and hence on mass-loss rates. This method is considered more reliable than other methods given the smaller number of variables involved \citep{1991ApJ...377..629L}. Recently, \citet{2022ARA&A..60..203V} proposed that estimating mass-loss rates via radio observations is likely to lead to the most reliable results and should be utilized more frequently. Such efforts have been made recently with the ALMA. \citet{2017MNRAS.464L..75F,2018A&A...617A.137F} conducted an ALMA survey of a Galactic young massive cluster at 3~mm and detected 21 WR stars and 21 OB super/hypergiants and estimated mass-loss rates. The CMB S4 survey, with its wide coverage and 1~mJy sensitivity at 1 arcmin resolution, aimed to meet sensitivity limits needed to produce an unbiased sample of such stars, which will be crucial to investigate how mass-loss rates vary with stellar parameters. 

\begin{figure}[h]
    \centering
    \includegraphics[width=0.6\textwidth]{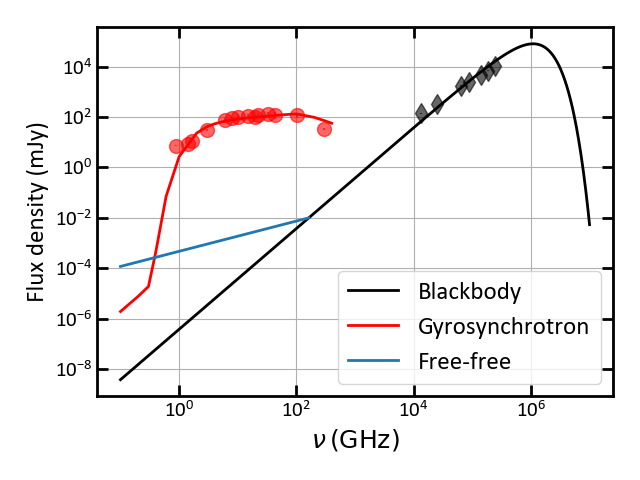}
    \caption{The spectrum of a magnetic B star HD\,142184 from radio to infrared bands. The thermal free-free emission produced by the stellar wind is estimated assuming a mass-loss rate of $1.2\times 10^{-9}\,M_\odot/\mathrm{yr}$ and a terminal wind speed of $900\,\mathrm{km/s}$ \citep{leto2021}.  Adpated from a figure in \citep{leto2021}.}
    \label{fig:hd142184_sed}
\end{figure}

A much less explored aspect of the mm-regime is its ability to constrain the spectra of non-thermal radio emission from magnetic OBA stars. A subset of these massive stars ($\sim10\%$) have large-scale, kG strength surface magnetic fields that are extremely stable \citep[e.g.][]{2012ASPC..465...42G}. In these magnetic massive stars, the interaction between the stellar wind and the magnetic field leads to the formation of co-rotating magnetospheres \citep[e.g.][]{andre1988}. In the magnetospheres, wind electrons are accelerated to relativistic energies. These electrons then produce incoherent gyrosynchrotron emission in presence of the magnetic field. The gyrosynchrotron spectra of magnetic massive stars extend from $\lesssim 1$ GHz to $\sim$100s GHz \citep{leone2004,leto2018} -- see Figure \ref{fig:hd142184_sed}. However, among the 50 reported radio-bright hot magnetic stars, only 10 have been observed at a wide enough range of frequencies to perform a meaningful integration of flux density over frequency \citep{leto2021,shultz2022}. Among these 10 stars, only two have flux density measurements above 44 GHz \citep[HD 124224 and HD 142184;][]{leone2004,leto2018,leto2021}. As a result, one needs to make ad-hoc assumptions about spectral shapes in order to estimate the radio luminosity. This is a key limitation of studies aiming to understand the role of different stellar parameters in governing the radio luminosity, a crucial step towards fully understanding particle acceleration in stellar magnetospheres \citep{leto2021,shultz2022,owocki2022}. 
 
The CMB-S4 survey had huge potential to significantly alleviate this problem (and this potential remains for the Simons Observatory). Next generation CMB surveys aim to cover the frequency range of 30-240 GHz, which is the frequency range where radio observation of magnetic hot stars is scarce. The expected sensitivity of 1 mJy at 1 arcminute resolution. Since the ``true'' radio luminosities of the majority of the magnetic massive stars are unknown, it is difficult to estimate the number of magnetic massive stars that will be detected. However, four of the ten magnetic massive stars with wide-band observations (lying at distances of 150-230 parsecs) exhibit flux densities in excess of 5 mJy at their highest frequency of observation (17 GHz, 20 GHz, 44 GHz and 292 GHz), showing that magnetic massive stars can produce significant amount of emission at mm-bands \citep{leto2017,leto2018,leto2020a,leto2020b,leto2021}. An expanded sample of magnetic massive stars, with observations spanning up to hundreds of GHz, will not only help in their precise estimation of the radio SEDs, but is also extremely likely to provide key insights about dependence of spectral extents (e.g. turn-over frequency) on stellar parameters.

\subsubsection{Strongly variable emission from colliding wind binaries (written by Tom Maccarone)}
Colliding wind binaries are also strong sources of radio and millimeter emission (e.g. \citealt{2006A&A...446.1001P,2005A&A...437..977A}).  For example, Eta Carinae shows $\approx$ 10 Jy level emission at 230 GHz \citep{2005A&A...437..977A}, with strong variability.  Such flaring could be seen across the Galaxy with future generations of CMB facilities, perhaps even opening up the discovery of new extreme colliding wind binaries.  




\subsection{Planetary nebulae (written primarily by Grazia Umana)}

The final evolutionary stages of low- and intermediate-mass stars are marked by significant mass-loss episodes, particularly during the asymptotic giant branch (AGB) phase. These events lead to the formation of dense circumstellar envelopes (CSEs), creating ideal conditions for dust formation.
As evolution progresses, the central star heats up until it reaches a temperature high enough to ionize the surrounding medium, ultimately transforming the object into a planetary nebula (PN). This process results in a complex distribution of material around the central star: highly ionized elements are concentrated near the star, while the outer regions of the nebula contain molecules and dust.\par
\begin{figure}
    \centering
    \includegraphics[width=0.6\textwidth]{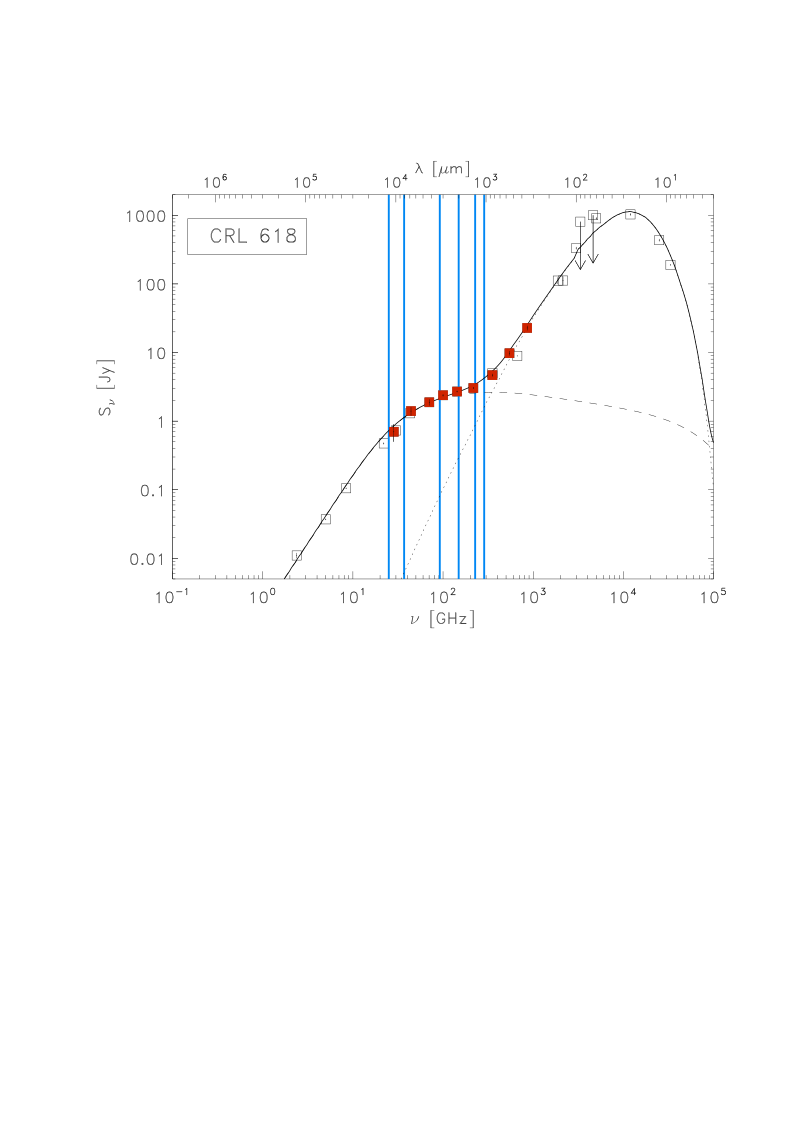}
    \caption{
    Model of the Spectral Energy Distribution of the young PN CRL618.
    The  figure is adapted from \citet{2015A&A...573A...6P}. Red squares are the Planck measurements. The frequencies covered by CMB-S4 are indicated as blue lines.}
    \label{fig:sed_CRL618}
\end{figure}
This distinct circumstellar structure gives rise to two primary components in the spectral energy distribution (SED) of a typical PN, with the most significant contributions appearing in the far-infrared to radio wavelengths. The ionized component of the CSE can be detected through its free-free emission, making planetary nebulae prominent radio sources. Additionally, dust absorbs stellar radiation and re-emits it as thermal emission, leaving a significant imprint on the far-infrared spectrum. This dust contribution accounts for approximately $40\%$ of a PN’s total flux and is particularly pronounced in younger PNe. In contrast, in older PNe, much of the circumstellar material has already dissipated.\par
Planetary nebulae and their progenitor stars play a crucial role in recycling material into the interstellar medium (ISM), making them key contributors to the chemical evolution of the Galaxy. Understanding the quantity of processed material released into the ISM, as well as its dominant chemical characteristics, is essential for studying galactic evolution.\par
The European Space Agency’s Planck satellite, originally designed to study the Cosmic Microwave Background (CMB), has also provided an invaluable all-sky survey of continuum emission at microwave and submillimeter wavelengths. Despite its modest angular resolution, Planck’s broad frequency coverage enabled a unique study of the spectral energy distributions (SEDs) of a small sample of bright PN \citep{2015A&A...573A...6P}. This allowed for a comprehensive analysis of their circumstellar envelopes (CSEs), covering both major components: ionized gas and dust (see Fig. \ref{fig:sed_CRL618}).

The improved sensitivity and angular resolution of next generation ground-based CMB surveys, compared to Planck, will enable the construction of complete SEDs for a much larger sample of Galactic PN, facilitating the analysis of both ionized gas and dust components. By modelling the spectral energy distributions, key parameters of PN envelopes—such as total mass, ionized fraction, dust temperatures, and emissivity properties can be estimated. This approach will also provide insights into the dust component and its interaction with free-free emission within these complex environments. \par
Once a significant sample of SEDs from Galactic PNe at different evolutionary stages is available, it will be possible to identify evolutionary trends. Such comparisons will shed light on how dust properties evolve from the AGB phase through the planetary nebula stage and, eventually, into the interstellar medium.

\subsection{HII regions (written primarily by Roberta Paladini)}
HII regions are formed when large associations of massive OB stars fully ionize - through their intense FUV radiation (6 eV $<$ h$\nu$ $<$ 13.6 eV) -  the neutral hydrogen gas in the surrounding interstellar medium. A photodissociation region (PDR) marks the separation between the neutral and ionized gas region: here the radiation from the central stellar association is strong enough to dissociate H$_{2}$ and other molecules but not so intense to ionize H atoms. HII regions represent the major signpost for massive star formation and are typically distributed along the Galactic plane ($|b| <$ 1 - 2 deg), closely tracing the spiral arms. 

The frequency range of $\sim$30 - 280 GHz covered by CMB-S4 is ideal for observing HII regions. The lower ($\sim$30 - 40 GHz) radio frequencies trace the thermal bremsstrahlung ({\em{free-free}}) emission arising from the inner ionized region, while the upper bands ($\sim$ 90 - 280 GHz) probe the continuum gray body emission associated with relatively large dust grains ($\sim$ 0.1 $\mu$m) in the PDR. In addition, the frequency range between $\sim$ 30 - 60 GHz offers the unique possibility of investigating the presence of Anomalous Microwave Emission (AME), an excess of emission at cm wavelengths that is often attributed to electric dipole radiation arising from rapidly spinning small dust grains  \citep{2018NewAR..80....1D}. Importantly, the AME is now recognized as a new component of emission from the Interstellar Medium, as well as an important foreground for CMB studies.  One of the most notorious detections of AME to date is indeed the HII region RCW 175 \citep{2012ApJ...754...94T}. Future CMB surveys have the potential of shedding definitive light on the carriers of this radiation.

\subsection{Supernova remnants and pulsar wind nebulae (written primarily by Roland Kothes) }

Supernova Remnants (SNRs) are formed in the aftermath of stellar explosions known as supernovae. Supernovae release huge amounts of energy ($\sim 10^{51}$~erg) into the interstellar medium. The result is an expanding shock wave that travels at supersonic speeds and sweeps up gas, dust, and magnetic fields forming what is known as a supernova remnant. Because we observe a two-dimensional projection of a spherical shell, the emission appears as a limb-brightened, typically bilateral, outer ring with well defined edges.

SNRs emit synchrotron emission across a very wide range of wavelengths, but they are most readily observed in the radio. Approximately 95\% of the known Galactic SNR population has been observed in the radio \citep{2025JApA...46...14G}. However, detailed studies are typically restricted to cm wavelength radio astronomy with frequencies $\nu$ between a few 100 MHz and a few GHz. SNRs have typically radio spectra with spectral indices of $\alpha = -0.5$ (flux $S \sim \nu^{\alpha}$). In many cases, interferometers at millimeter wavelengths have largest angular scales too small to recover all the supernova remnant flux reliably, an issue alleviated by the use of single dishes.  CMB-S4 will provide a unique extension to the radio data of Galactic SNRs so that we can study the spectral behaviour at high frequencies, looking for high frequency turnovers or flattening and local spectral variation.

In addition to these shell-type SNRs there is a subset called pulsar wind nebulae (PWNe). They are also known as plerions or filled-centre SNRs, because of their centrally brightened synchrotron emission. Core-collapse supernova explosions typically leave a neutron star behind. Fast rotating neutron stars, also known as pulsars, produce a steady energetic wind of relativistic particles and magnetic field interacting with the expanding ejecta. This pulsar wind creates a nebula, in which the relativistic particles travel through the magnetic field producing synchrotron emission observable from radio to the $\gamma$-ray band.

\begin{figure}[h]
    \centering
    \includegraphics[width=0.65\textwidth]{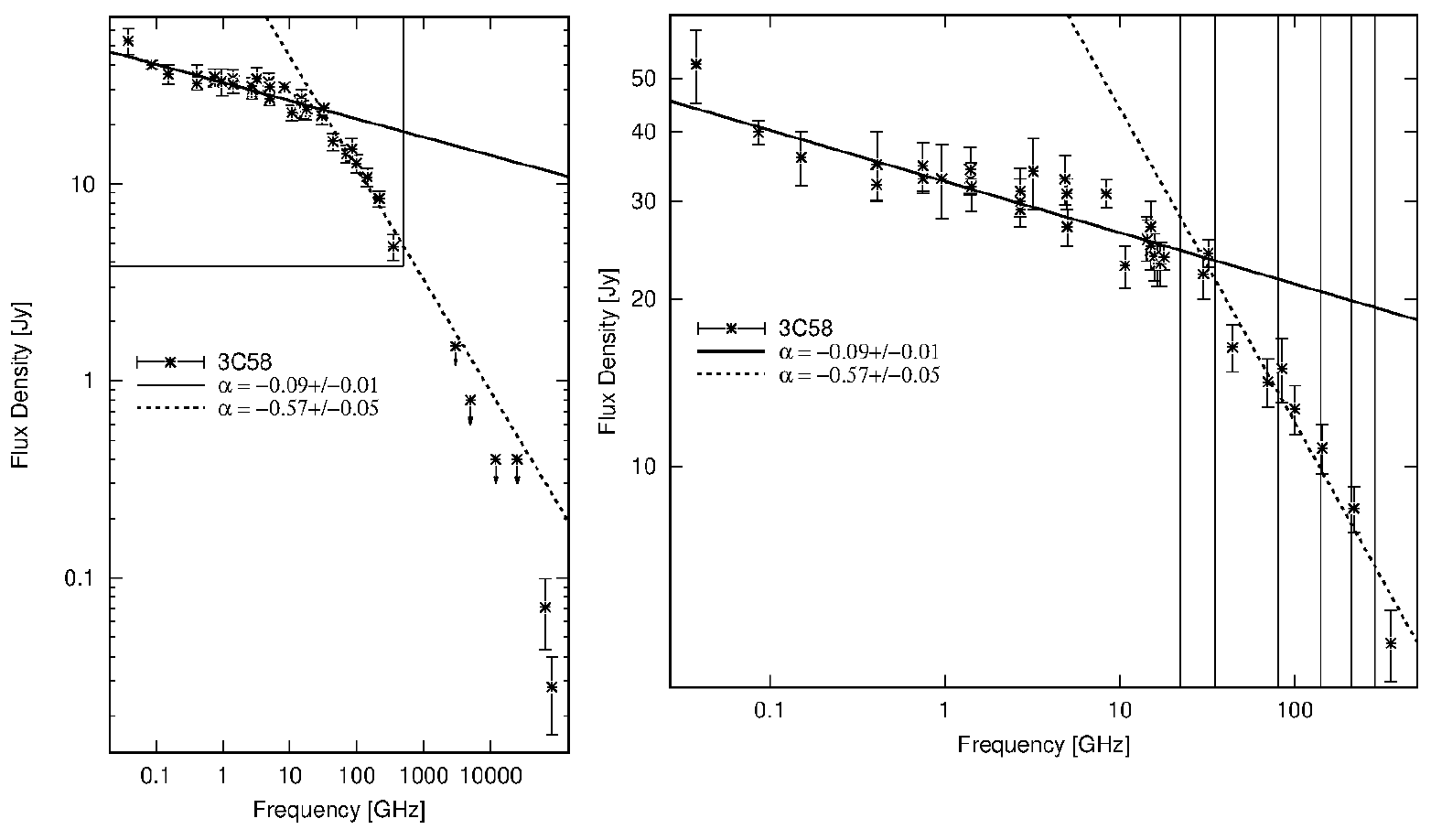}
    \caption{
    Continuum spectrum of the pulsar wind nebula 3C58. The frequencies covered by CMB-S4 are indicated by vertical lines. The spectrum was shown in \citet{2017hsn..book...97K} and this represents a modification of those plots.}
    \label{fig:spec3c58}
\end{figure}

PWNe typically exhibit broken power-law spectra with flatter radio indices $\alpha$ between $-0.3$ and 0.0 and steeper X-ray spectra. A ``cooling break'' in the spectrum is expected because high-energy synchrotron-emitting particles have
relatively short lifetimes compared to the lifetime of the PWNe \citep{2000ApJ...539L..45C}. However, some of the breaks found in PWNe spectra are not consistent with what is predicted by
synchrotron cooling, such as the break in the radio spectrum of the PWN 3C~58 (Fig.~\ref{fig:spec3c58}), which is supposed to result from a break in the energy spectrum of the relativistic particles \citep{2017hsn..book...97K}. Those breaks are not well understood. The unique high frequency radio data aimed to be provided by CMB-S4  (and still to be provided by SO) will give us the opportunity to study spectral breaks of a large number of PWNe. It will help to distinguish between the two types of breaks so that we can study electron acceleration mechanisms and the role that the magnetic field plays in the evolution of PWNe.

\subsection{Other persistent Galactic phenomena}
A few other persistent classes of emitters are expected to be seen.  Evolved low mass stars can be both transient and persistent sources, and are covered in section \ref{lowmassstars}.  Some past work indicates that Planck already provides useful constraints on both debris disks and ``exo''-Oort clouds around nearby stars \citep{2020AJ....159..210N}; the improved sensitivity of next generation CMB surveys would either lead to discoveries or enhance the upper limits.  In fact, even the South Pole Telescope's Sunyaev-Zel'dovich effect survey (SPT-SZ) detected the debris disk star, $\beta$ Pic, as well as the star RZ~Sgr, which has a known dust shell \citep{eve20}.  Finally, cool clumps of gas were noted with Planck \citep{2016A&A...594A..28P, 2020ApJS..251...20D}, which can be sites of star formation; next generation CMB surveys with higher angular resolution should be able to find more of such objects, and monitor them for variability.

\section{Transients and Time-Domain Astrophysics}




\subsection{Asteroids (written by Paul Chichura, Bhaskar Mondal, Siegfried Eggl)}

Understanding the distribution and composition of asteroids has led to a transformation in our understanding of the formation and evolution of our Solar System \citep{2015aste.book....3M}.
CMB-S4 will provide critical observations of asteroids in a wavelength regime that is complementary to other large-scale surveys.
Typically, most asteroid studies are conducted at optical or infrared (IR) wavelengths with some planetary radar data being collected for larger objects or near-Earth asteroids (NEAs). Dedicated exploration and observation campaigns have led to a much better understanding of the composition and origin of a subset of the asteroid population \citep[e.g.][]{prockter2002near,yoshikawa2015hayabusa,lauretta2017osiris, tsuda2020hayabusa2,chabot2024achievement}.
Survey experiments, have historically enabled systematic discovery and study of asteroids in larger numbers\citep{2015aste.book..795J}.
In recent decades, survey experiments with a large impact on asteroid science include the Lincoln Near-Earth Asteroid Program  (LINEAR --\citealt{stokes2000lincoln,stuart2001near}), the Catalina Sky Survey (CSS -- \citealt{1998BAAS...30.1037L}), Panoramic Survey Telescope and Rapid Response System (Pan-STARRS -- \citealt{2002SPIE.4836..154K}), Asteroid Terrestrial-impact Last Alert System (ATLAS -- \citealt{2008IAUS..248..217L}), the Near Earth Object Wide-field Infrared Survey Explorer (NEOWISE --  \citealt{2011ApJ...731...53M, 2018PASP..130f4505T}), the European Space Agency's \textit{Gaia} mission,  and the Zwicky Transient Facility (ZTF) \citep{erasmus2021discovery,ip2022discovery,bolin2022discovery} to name a few.
The next generation of survey experiments will soon continue this science: the Vera C. Rubin Observatory's Legacy Survey of Space and Time (LSST) will discover and characterize millions of previously unknown solar system objects \citep{schwamb2023tuning}, and ESA's Euclid \citep{carry2018solar, guy2022rubin} and the Nancy Grace Roman Space Telescope (Roman) \citep{2021BAAS...53d.030H} have the potential to discover thousands of objects in rare populations. 

Measuring asteroid thermal emission, particularly at IR wavelengths, is one typical way to gather information about the outer surface compositions of asteroids \cite[e.g.][]{2011ApJ...731...53M}.
However, the composition of asteroid regolith, i.e. the unconsolidated rocky surfaces of asteroids, remains poorly understood.
Regolith compositions can be better constrained by measuring thermal emission at longer observing wavelengths, since the surfaces become more transparent to longer wavelength light.
That is, longer wavelength observations measure thermal emission originating deeper within the asteroids' cooler interiors \cite[e.g.][]{1976Icar...27..183U, 1977cami.coll..257C, 1982AJ.....87.1593J}.
Yet, there is a relative dearth of asteroid observations taken at wavelengths longer than IR, and many of the existing observations at these wavelengths show a flux deficit as large 25\% below what is expected after extrapolating from IR-based modeling \cite[e.g.][]{1982AJ.....87.1593J, 1988AJ.....95.1263W}.
Multiple hypotheses are in circulation that attempt to explain this flux deficit with competing implications for regolith composition \cite[e.g.][]{1992AJ....104..405R, 2013Icar..226.1086K}.

This has led to a recent reinvigoration of asteroid science conducted at mm and longer wavelengths.
For instance, targeted observations of solar system objects were carried out with the Atacama Large Millimeter Array (ALMA) and include (1) Ceres \citep{2020AJ....159..215L}, (3) Juno \citep{2015ApJ...808L...2A}, (16) Psyche \citep{2021PSJ.....2..149D}, (22) Kalliope \citep{2024PSJ.....5..230D}, and Centaurs and trans-Neptunian objects \citep{2017A&A...608A..45L}.
Discerning thermophysical properties from these measurements requires complex thermal modeling, and these studies have helped explain some of the observed mm flux deficit by placing constraints on the thermal inertia of the asteroid regolith.
Despite the success of those dedicated studies, they come at a scientific opportunity cost.
Wide-field surveys conducted at mm wavelengths can serendipitously observe asteroids passing through their fields and provide ``free'' observations of larger asteroid populations, thus ensuring coverage of a vast variety of shapes and target compositions.  
Recently, methods have been created based on ``shift-and-stack'' procedures to recover measurements of asteroid thermal emission in CMB survey data.
\citet{2022ApJ...936..173C} provided the first of these measurements on three asteroids in data from the South Pole Telescope, and \citet{2024ApJ...964..138O} later expanded on these methods for 170 asteroids with data from the Atacama Cosmology Telescope.
Similarly, next generation CMB surveys will be able to observe asteroids in their survey data and help fill the gap of asteroid observations at mm wavelengths.

The number of asteroids to be observed by a CMB survey depends on its sky coverage, its eventual point-source sensitivity, and the length of time an asteroid is present in its fields.
We predict which asteroids could have been observed passively by CMB-S4 by following a procedure similar to that described in \citet{2022ApJ...936..173C}.
We compile a list of potentially visible objects by searching the JPL Small-Body Database Search Engine \citep{2020ascl.soft09023G}, query object ephemerides over the course of the survey using \texttt{astroquery} and JPL HORIZONS Web-Interface \citep{2019AJ....157...98G, 1996DPS....28.2504G}, estimate each object's brightness at the times it is present in the survey field using the Standard Thermal Model \citep{1986Icar...68..239L}, and estimate noise levels based on how long each object will be visible.
Figure \ref{fig:asteroids} shows the results of these predictions.
Given the estimated sensitivity of each observing band and the spectrum for asteroid thermal emission, CMB-S4 would have observed asteroids with the highest S/N in the 145~GHz band.
At 145~GHz, CMB-S4 would have observed around 1,250 asteroids with $S/N\geq3$ and around 611 objects with S/N$>10$.
Many of these objects will be observed with high S/N in multiple bands; over 900 objects will be observable in three or more bands with $S/N \geq 3$.
The CMB-S4 data would have produced at least an order of magnitude increase in the number of asteroid measurements available at mm wavelengths, and such data will be critical in asteroid modeling to determine their surface properties.
Next generation CMB surveys will have a significant impact on our understanding of the observed flux deficit at wavelengths longer than IR and help narrow the field of possible explanations.

\begin{figure}[t]
    \centering
    \includegraphics[width=0.9\textwidth]{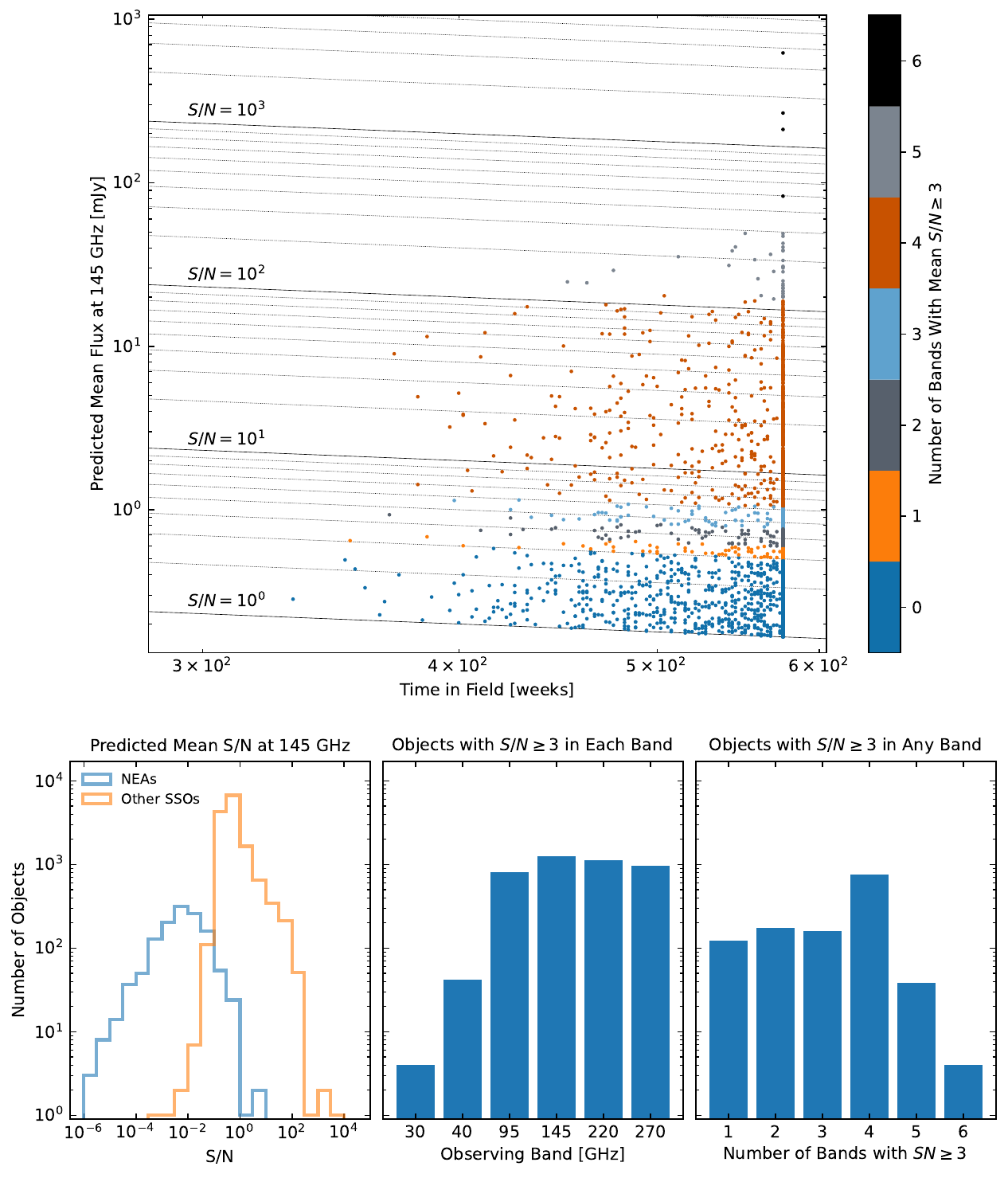}
    \caption{
        Asteroids predicted to be observable with CMB-S4.
        \textit{(Top:)} the total time each object will appear in the field and the mean predicted flux at 145~GHz during those times.
        S/N at 145~GHz is predicted based on the estimated point source sensitivity of CMB-S4 and the time each object appears in the field; only those objects with $S/N \geq 1$ at 145~GHz are plotted.
        Each object is colored by the number of observing bands in which the object is expected to be observed with $S/N \geq 3$.
        \textit{Bottom left:} a histogram of expected S/N at 145~GHz for different types of sources.
        \textit{Bottom center:} a histogram of the number of asteroids expected to be observed with $S/N \geq 3$ in each observing band.
        \textit{Bottom right:} a histogram of the total number of observing bands in which each object will observable with $S/N \geq 3$.
    }
    \label{fig:asteroids}
\end{figure}

\subsection{Other solar system phenomena expected to produce millimeter emission (written by Tom Maccarone based on ideas contributed largely from Paul Chichura and Gil Holder)}

A few other classes of solar system objects may be millimeter transients.  Comets can be sources of millimeter emission \citep{1992Icar..100..187J}.  Under some circumstances, ``Planet 9'' might be detectable with CMB surveys, as well \citep{2016ApJ...822L...2C,2021ApJ...923..224N}.

\subsection{Galactic Transients \& Variables} 
A wide variety of stellar phenomenona lead to variable millimeter band emission.  Because most of the past work with CMB surveys has spent relatively little time observing the Galactic Plane, past knowledge of Galactic phenomena comes primarily from pointed observations, or from nearby or halo stars located in the high Galactic latitude fields.  A few dedicated searches of the Galactic Plane have been done with the South Pole Telescope, and these already have discovered new phenomena, such as flaring emission from long-period accreting white dwarfs, likely to represent magnetic reconnections in the accretion disk \citep{2026ApJ...997..133W}, and have significantly expanded the sample of millimeter detections of symbiotic stars \citep{2026arXiv260501022T}.

\subsection{Evolved low mass stars (written by Lynn Matthews)}\label{lowmassstars}

\bigskip

For low-to-intermediate mass stars ($0.8\lesssim M_{\star}\lesssim 8 M_{\odot}$),
including stars like the Sun, evolution onto the
asymptotic giant branch (AGB) marks the final thermonuclear burning stage in the life of the star -- see review by \citet[]{2018A&ARv..26....1H}.
The AGB phase is characterized by dramatic
increases in both the size and luminosity of the star, reaching, respectively,  diameters of up to several AU and luminosities of up to
$L_{\star}\gtrsim10^{4}~L_{\odot}$. At the same time, the stellar effective temperature cools to
$\sim$2500--3000~K. Other hallmarks of the AGB phase include large-scale radial pulsations with periods of order a year
and high rates of mass loss ($\dot{M}\sim 10^{-8}$--$10^{-4}~M_{\odot}$ yr$^{-1}$)
  through cool, dense, low-velocity winds ($V_{\rm out}\sim$10~km s$^{-1}$).
  Importantly, AGB winds are enriched in dust grains and
  heavy elements. Thus these stars
  serve as a primary source of dust and chemical enrichment in galaxies (e.g., \citealt{2005pcim.book.....T}; \citealt{2010MNRAS.403.1413K}).

Unfortunately, we currently lack a comprehensive and self-consistent picture of AGB mass loss and its impact on
  the subsequent stellar evolution and on the processing and recycling of cosmic matter.
This has implications not only for
  stellar astrophysics, but also for extragalactic astronomy and cosmology, where this contributes to
  uncertainties in topics ranging from stellar population synthesis (e.g., \citealt[]{2014A&A...565A...9S})
 to prescriptions for
gas recycling and chemical evolution in galaxies (e.g., \citealt[]{2011ApJ...734...48L}; \citealt{2019ApJ...875..109G}).

\subsubsection{Thermal Emission\protect\label{sec:radiophotospheres}}
It is  well-established that observations of AGB stars at centimeter, millimeter, and submillimeter wavelengths are able to provide valuable measurements of the physical properties of AGB stars, as well as crucial insights into
their atmospheric physics and mass-loss process (see review by \citealt[]{2024IAUS..380..275M}). As one example, the cool,
extended atmospheres and circumstellar envelopes (CSEs) of AGB stars give rise to emission from a wide range of molecular emission  lines that can be used to characterize the mass-loss rate and outflow velocity of the wind
(e.g., \citealt[]{2020Sci...369.1497D}; \citealt{2020A&A...640A.133R}; \citealt{2022MNRAS.512.1091S}). Additionally, AGB stars emit optically thick
thermal bremsstrahlung (continuum) emission at centimeter through submillimeter
wavelengths from a {\it radio photosphere}, lying at $r \sim 2R_{\star}$ 
\citep{1997ApJ...476..327R}, where $R_\star$ is the classical photospheric radius. 
The radio photosphere  lies adjacent to an opaque
molecular layer known as the ``MOLsphere'' (\citealt{2004A&A...426..279P}; \citealt{2008A&A...489.1271T}), and just interior to the so-called dust-formation zone at $\sim 3-4 R_\star$ that is believed to play a major role in launching the stellar wind  (\citealt{1975ApJ...198..583K}; \citealt{2015ASPC..497..333H}).  This makes observations of radio photospheres of particular interest for understanding the dynamic atmospheric properties of AGB stars and the physics of their mass-loss process, since the radio photosphere occupies a critical region of the stellar atmosphere where the effects of pulsation, convection, and/or shocks, and other key processes responsible for the transport of material from the stellar surface to the outflowing wind may manifest (e.g., \citealt[]{1997ApJ...476..327R}; \citealt{2009MNRAS.394...51G}; \citealt{2018AJ....156...15M}).

For the nearest AGB stars ($d\lesssim$200~pc), the radio photospheres subtend an angular sizes of up to a few tens of milliarcseconds (mas), with the size systematically decreasing at shorter wavelengths owing to the wavelength-dependence of the opacity \citep{1997ApJ...476..327R,2015ApJ...808...36M}. This means that a number of the nearest AGB stars can be spatially resolved using the longest-baseline configurations of the Karl G. Jansky Very Large Array (VLA) and the Atacama Large Millimeter/submillimeter Array (ALMA). Recently, a number of studies have taken advantage of these two
facilities to directly measure the size and shape of radio photospheres, constrain the
run of brightness temperature as a function of height in the stellar atmosphere, and search for evidence of giant convective cells and other irregularities in the brightness distribution (e.g., \citealt[]{1997ApJ...476..327R,2007ApJ...671.2068R,2012A&A...543A..73M,2015ApJ...808...36M,2018AJ....156...15M,2017NatAs...1..848V,2019A&A...626A..81V,2022VJSTE..64...16H}). 

With its angular resolution of $\gtrsim1'$, next generation CMB surveys will not be capable of spatially resolving radio photospheres.
Nonetheless, they have the potential to resolve another key dimension of the dynamic atmospheres of these stars, namely their temporal behavior. As noted above,
AGB stars undergo radial pulsations with typical periods of order one year. Over the course of the pulsation cycle this leads to variability
at optical wavelengths by as much as a thousandfold (e.g., \citealt[]{2002ApJ...568..931R}),  and in some cases, these optical variations
have been studied by naked eye observers for centuries (e.g., \citealt[]{1997JAVSO..25..115H}). However, much less is known about their variability at centimeter and millimeter wavelengths.

\begin{figure}[t]
    \centering
    \includegraphics[width=0.9\textwidth]{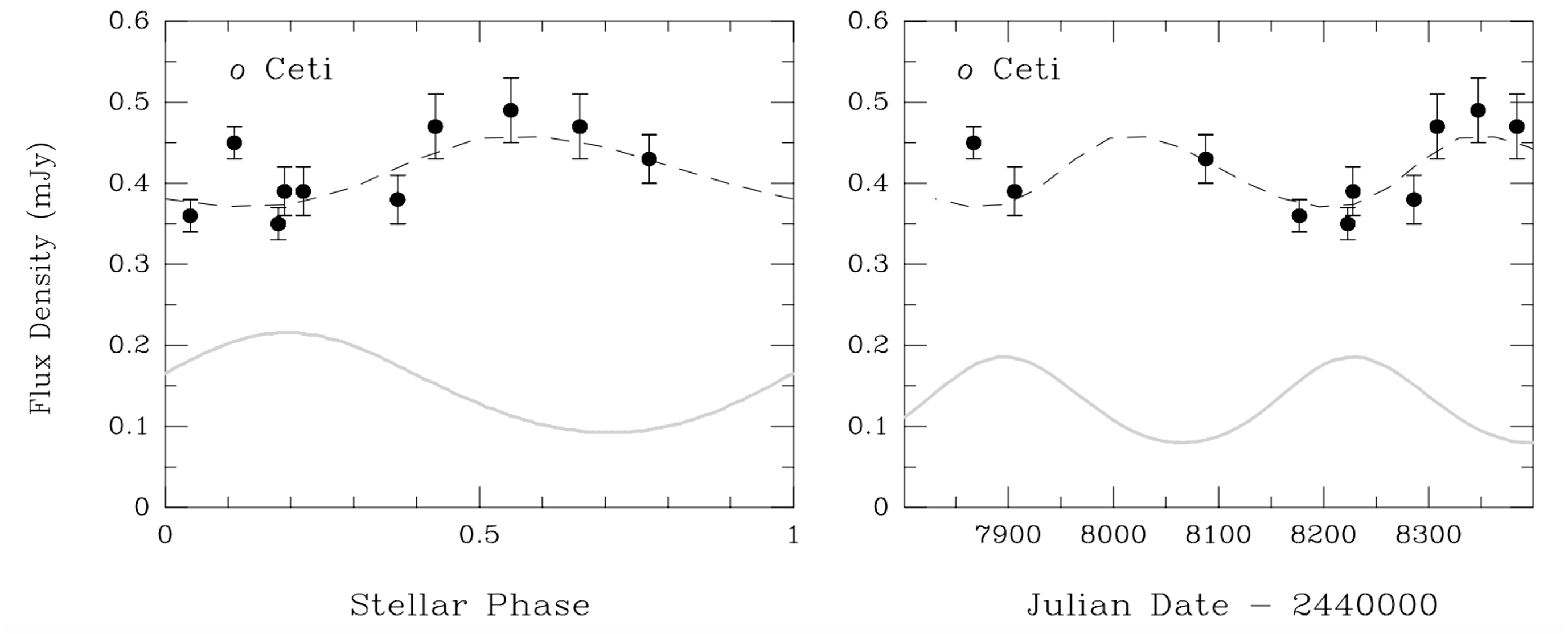}
    \caption{Radio light curve for the AGB star Mira~A ($o$~Ceti) at 8~GHz adapted from \citet{1997ApJ...476..327R}. The left panel shows individual measurements folded as a function of stellar pulsation phase, while the right panel shows the same data plotted as a function of Julian date. The solid gray line indicates the flux density predicted by a simple model of the optical photosphere. The dashed lines show predictions from  a ``shock'' model of the radio photosphere from \citet{1997ApJ...476..327R}. The amplitude of the observed variations ($\lesssim$15\%) place constraints on the amplitude and  damping of atmospheric shock waves. Preliminary evidence suggests that variations in the emission at millimeter wavelengths, which arises from deeper in the atmosphere, may be somewhat larger (\citealt{2018AJ....156...15M}). Light curves obtained from CMB-S4 data for nearby AGB stars are expected be able to test this.}
           \label{fig:radiolightcurve}
           \end{figure}

Indeed, the pulsation cycle of AGB stars are expected to have an impact on the properties of the radio photosphere over time.
For example, radial pulsations, in combination with convective processes,
are expected to produce atmospheric shocks, whose propagation will produce fluctuations in both density and
temperature of the atmosphere. Depending on the amplitudes of these shocks and how quickly they are damped, this in turn will
impact that observed flux density of the radio photosphere (\citealt{1997ApJ...476..327R,2002ApJ...568..931R,2009MNRAS.394...51G}). 
The appearance/disappearance of giant convective cells or other ``surface'' features on the radio photosphere may also lead to variations over time, particularly at (sub)millimeter wavelengths. This means that monitoring the radio light curves of AGB stars has the potential to place constraints on the amplitude of their atmospheric shocks, as well as the timescale for the development and destruction of large convective cells. In addition to this, preliminary evidence suggests that radio variability increases at shorter wavelengths (\citealt{2018AJ....156...15M}), implying that
the comparison of (quasi-)simultaneous radio light curves at different radio frequencies may be able supply insights into possible opacity changes in the atmosphere as a function of height.

Despite these motivations for monitoring radio light curves of AGB stars, exploration of this topic has been limited. 
\citet{1997ApJ...476..327R} published the first
radio light curves for a handful of AGB stars based on VLA observations at 8~GHz (Figure~\ref{fig:radiolightcurve}). Based on those data they found evidence that atmospheric shock speeds must
be limited to $\lesssim$5~km~s$^{-1}$ and/or that damping of the shocks must occur interior to $r\sim2R_{\star}$. However, there has been little subsequent work
on this topic. A primary reason is that sensitive, well-calibrated measurements with a long temporal baseline---and ideally, with multi-frequency
coverage---are challenging to obtain with existing facilities  like the VLA and ALMA owing to scheduling constraints
and other practical considerations. Another challenge is that at millimeter wavelengths, 
typical calibration uncertainties of ALMA and VLA measurements ($\sim$10\%) may be comparable to the expected intrinsic variations of the star, making it difficult
to deduce general trends from data that are sparsely sampled in the time domain.

We can estimate the predicted mean flux density, $S_{\nu}$, of a radio photosphere at millimeter wavelengths as:

\begin{equation}
S_{\nu} = 0.50\left(\frac{\nu}{10 {\rm GHz}}\right)^{1.86}\left(\frac{D}{{\rm 100 pc}}\right)^{-2} ~~ {\rm mJy}
\end{equation}

\noindent (see Eq.~7 of \citealt{1997ApJ...476..327R}). Using this formula we find that in the three lowest frequency CMB-S4 bands
(27, 39, and 93~GHz), predicted flux densities are $\lesssim$30~mJy for stars with $d\le$100~pc, implying detections would be at a level of $<3\sigma$
in  weekly co-added data, where typical RMS noise levels are expected to be $\sim10$~mJy beam$^{-1}$. However, in the three highest frequency
bands, predicted flux densities are, respectively,  $\sim$72~mJy (at 145~GHz), $\sim$164~mJy (at 225~GHz), and $\sim$242~mJy (at 278~GHz), implying that
robust ($\ge7\sigma$) detections should be feasible. While the sample of AGB stars lying within such a nearby volume, and within
the field-of-view of the proposed CMB-S4 Widefield Survey will be small (perhaps $\sim$20 stars; e.g., \citealt[]{2016MNRAS.461.3036O}), nonetheless, access to a set of
such high-cadence, multi-band
radio curves for a sample of this size would be unprecedented. While obtaining these measurements will require the averaging of data over
one-week timescales, the expected variability timescales of these stars are sufficiently long that temporal blurring is not expected to be
a significant limitation.

Another possible application of these CMB survey data sets would be characterizing the spectral energy distribution (SEDs) of these stars across the millimeter bands. The SED shape of the radio photosphere is not predicted to vary significantly with time (\citealt{1997ApJ...476..327R}), but this has yet to be rigorously empirically tested.
The results would have implications for the validity of current radio photosphere models, for evaluating possible contributions of dust
to the millimeter flux of high mass-loss rate stars, searching for evidence of chromospheric emission in AGB stars, and also for identifying the
possible presence of non-thermal emitting companions (see below).

\subsubsection{Non-thermal Emission\protect\label{sec:nonthermalAGB)}}
While all AGB stars are expected to be thermal continuum emitters based on the presence of their radio photospheres (see above), 
there are a number of lines of evidence that at least some AGB stars (or AGB star systems) may also emit non-thermal radio emission.

\paragraph{Scenario 1: (Transient) Non-thermal emission from the AGB star itself} Polarization measurements of molecular masers (OH, H$_{2}$O, SiO)
in the extended atmospheres of AGB stars have been interpreted to suggest that these stars may host significant magnetic fields, with strengths up to
$\sim$1--10~G (e.g., \citealt[]{2018CoSka..48..187V}). Based in part on such evidence, \citet{2003ApJ...592..498S} predicted that magnetic reconnection events on the surfaces of
AGB stars may lead to long-duration flaring, lasting anywhere from a few days to roughly a year. One possible piece of evidence for the occurrence of such
an event was the {\it Chandra} X-ray observation of the Mira~AB binary system obtained by \citet{2005ApJ...623L.137K}. Their {\it Chandra} data had sufficient
spatial resolution to separate the AGB star, Mira~A, from its (probable) white dwarf companion, Mira~B, clearly showing the X-ray emission to be associated with the AGB star itself.

\paragraph{Scenario 2: Non-thermal emission from a companion} The possible presence of binary companions to AGB stars has long been a topic of
considerably interest, since most AGB stars are expected to evolve into planetary nebulae (PNe), and it is widely believed that companions play
a significant role in the shaping of these nebulae, helping to account for the broad diversity of PNe morphologies, including the presence of axisymmetries and other complex
structures (e.g., \citealt[]{2009PASP..121..316D}). Furthermore, there is now growing evidence that binary companions also play a significant role in shaping the wind ejecta even during the
AGB stage (e.g., \citealt[]{2019IAUS..343..164S,2020Sci...369.1497D}). However, a challenge is that identifying AGB stars' companions is extremely difficult at optical or infrared wavelengths owing to the high luminosity of the AGB star itself.

Several lines of evidence support the possibility that non-thermal radio emission may be one detectable hallmark of binarity in AGB stars. For example,
{\it GALEX} revealed a population of AGB stars with strongly variable far-ultraviolet emission, suggesting the presence of hot companions or
companions with hot accretion disks \citep{2008ApJ...689.1274S}, and \citet{2016MNRAS.461.3036O} reported that $\sim$60\% of AGB stars within $d<$500~pc
have near-ultraviolet excesses, indicative of main sequence companions. In response,
\citet{2018ASPC..517..403S} performed a case study of one ultraviolet-excess star, Y~Gem, using
the VLA at three frequencies: 5.5, 22, and 30.5~GHz. He found that the radio fluxes
were $>$100$\times$ brighter than expected for (thermal) radio photospheric emission.
Furthermore, the fluxes were seen to increase by an additional
order of magnitude during a second epoch of observations, further indicative of a nonthermal origin. Indeed, the inferred spectral index was consistent with gyrosynchrotron emission.
Such emission, if associated with other nearby AGB stars, should be readily detectable in the CMB 
survey products, even in the lower frequency bands. This could offer
valuable new statistics on the frequency of non-thermal emission and radio
flares connected with a sample of up to $\sim$100 AGB stars, including those both with and without suspected companions. 

\subsection{Symbiotic binaries (written by Tom Maccarone, Chris Tandoi and Gil Holder)}

Symbiotic stars are traditionally formally defined in \citet{Allen1984} as systems containing a red giant plus a star hot enough to excited the He~II 4686 Ang emission line.  In practice, such systems are predominantly binaries with mass transfer from a red giant to a white dwarf or neutron star.  At least two accreting black holes, GRS~1915+105 and V404~Cyg, formally meet the definition as well, but their observational properties are generally more in line with those of the accreting black holes with dwarf or subgiant donors, and they are generally not classed with the symbiotic stars.  In addition to the differences in classes of the accretors, the donors can be ``S-type" of ``D-type", based on whether the optical/infrared continuum is dominated by stellar light, or dust reprocessing, respectively, with the latter class presumed to be mostly Mira variables \citep{AllenGlass1975}.  Because most of the known objects have white dwarf accretors, we will focus on them, and then briefly address what can be done in systems with neutron star accretors.

These systems are of astrophysical interest as they may be a channel of Type Ia supernova progenitor \citep{1982ApJ...253..798N}, and are almost certainly a major channel of progenitors for double white dwarfs (and hence the progenitors of the other most likely class progenitors of Type Ia supernovae).  They give unique opportunities to understand dust production in Miras, with an illuminating source from the accretor.  They also exhibit nova explosions in which there are interactions with the donor star's wind, allowing studies of shocks in different circumstances than the standard classical novae which are produced in cataclysmic variables.

Symbiotic stars have long been known to emit in the high frequency radio and millimeter bands.  The first systematic interferometric study \citep{Seaquist1984} of these objects found that they are frequently detected in the centimeter radio band, and generally show inverted spectra at low frequencies.   The spectral indices are often steeper than the $\nu^{+0.6}$ shape expected from ionized stellar winds \citep{WrightBarlow}, suggesting asymmetric emission regions, rather than spherical ones \citep{Seaquist1984}.  At higher frequencies, they often show flattening of their spectra to indices closer to 0 \citep{Dickey2021}.  The radio luminosities generally are at least approximately proportional to the equivalent width in H$\beta$ \citep{Seaquist1984}, which is easier to measure than H$\alpha$ because of the presence of a bright, red star.  A recent analysis of the SPT and ACT surveys of symbiotic stars detected 31 of these objects, including several which had not been previously seen, and one which was inferred to have had enhanced emission due to a nova, based on its non-detection with Herschel\citep{2026arXiv260501022T}.

As large surveys in the millimeter and submillimeter bands became available, it became clear that the D-type emitters generally show a second emission component in the spectral window between the radio and the near-infrared, of thermal reprocessing from the dusty region \citep{SeaquistTaylor,Ivison1995}.  It is also sometimes found that there is a break from a spectral index of +0.6 to a nearly flat spectrum at close to 100 GHz \citep{SeaquistTaylor}, suggesting that in that system, there is an inner radius to the radio emission, perhaps because its emission is driven by a collision between the wind from the shell-burning white dwarf and the wind from the Mira star companion \citep{SeaquistTaylor}, rather than being entirely driven by photoionization.

Symbiotic stars frequently show nova explosions, which have some key differences relative to the standard classical novae discussed below --  see \citet{Munari2025} for a review.  It appears that these systems are more likely to be recurrent nova than are novae with dwarf star donors. Because of the large volume of red-giant material, flash ionization of the wind may take place upon nova ignition, and daily observations of these systems as can be expected from future CMB projects may give the first indications of new symbiotic novae, especially in systems that will be detected for the first time, and especially in systems that are highly reddened so that the optical brightening is not detected.  Obtaining data at many frequencies, from a combination of CMB survey data, and radio monitoring, is crucial for separating out which emission is thermal versus synchrotron, as both are often present \citep{Molina2024}.

The symbiotic novae frequently have very long-lived phases of nuclear burning, which has been ascribed to having accretion rates that are large enough that once the surface of the white dwarf becomes hot, the accretion rate is high enough to sustain fusion and keep the surface hot.  Some of these systems may be genuinely stably fusing, while others may have fusion episodes longer than the timescale for good measurements.  Follow-up observations may find resolved shells which can be used to help distinguish between the two cases \citep{MooreBildsten, Ilkiewicz2024}.

There is a wide range of millimeter fluxes seen for symbiotic novae in outburst, but typical values indicate peaks at a few mJy at Galactic Center distances \citep{Molina2024} at 30 GHz (likely with a strongly inverted spectrum), and durations of months at brightnesses near the peak.  These should make such events easily detectable with a monitoring campaign of similar to the baseline aspirations for CMB-S4.  
Some of the persistent symbiotic binaries have shown much brighter radio and millimeter fluxes.  E.g. H 1-36 has shown a 230 GHz flux density of $55\pm$16 mJy, and is at a distance of 4.5 kpc \citep{Ivison1995}.  These systems will stand out in surveys of the Galactic Plane, which has mostly been ignored by past CMB projects.  They are likely to show variability at a level that will be hard to confuse with planetary nebulae, which are the most common source class that can be confused with symbiotic stars \citep{SeaquistTaylor}.  Given that current catalogs of symbiotic binaries appear to show a real dearth of sources near the Galactic Center (see e.g. \citealt{Merc2019}), it is likely that sensitive millimeter-band surveys of the whole Galactic Plane will reveal a substantial new population of symbiotics.

The expectations of what we can learn from symbiotic binaries with neutron star accretors are likely more modest.  This is an extremely rare class of system, with only about a dozen known strong candidates, most of which are weakly accreting \citep{Yungelson2019}.  Even the nearest and brightest object, GX~1+4, shows only quite weak ($\approx 0.1$ mJy at 9 GHz -- \citealt{vandeneijnden2018}) radio emission, so either strong variability \citep{2026ApJ...997..133W}, strong differences from source to source, or and extremely inverted spectrum will make these objects detectable with near-term CMB experiments.

\subsection{Stellar (magnetic reconnection) flares (written by Rachel Osten and Meredith MacGregor)}\label{stellar-flares}

Magnetic reconnection flares are the most dramatic examples of variability that stars in the cool half of the Hertzsprung-Russell diagram will exhibit while they are on the main sequence. The basic physical process \citep{BenzGudel2010} involves energy liberation from reconnection high in the stellar atmosphere (corona) following jostling  of field lines from convective motions in the visible part of the atmosphere (photosphere). 
Energy goes into particle acceleration and plasma heating as well as mass motions, producing signatures across the EM spectrum.  
While there is a rich heritage of studies at other wavelengths \citep[optical, UV, X-ray, microwave;][]{Kowalski2024}, mm wavelengths have only recently received attention. 
The ubiquity of magnetic fields threading the outer convection zone and heating plasma at atmospheric layers above the temperature minimum region for stars in the cool half of the HR diagram justifies 
assuming that the same basic physics seen in detail on solar flares is also at play in flares seen on these stars.

There are three categories of ``usual suspects" for cool stellar types that can be expected to display extreme magnetic activity, including flares. 
Two categories stem from considering that fast
 rotation is key to enhancing magnetic activity signatures, due to the well-known rotation-activity correlation for cool stars. 
 For single stars this means that young stars tend to exhibit enhanced levels of magnetic activity (including flaring), as they rotate rapidly initially, and experience magnetic braking and spin-down due to angular momentum loss in the form of a magnetized wind. 
 Stars which are part of a tidally locked binary system have spin and orbital angular momenta coupled, resulting in these stars maintaining fast rotation with age and even spinning up.
 Binary systems of RS CVn-type (active, tidally locked binaries with at least one evolved star)- and BY Dra-type (active tidally locked binaries with two main sequence stars) exhibit enhanced levels of magnetic activity into Giga-year ages, including frequent and extreme flares, because of this. 
 The third category of stellar type associated with frequent and extreme flaring is that of low-mass stars, where a deepening convective envelope in the stellar interior enhances dynamo generation of magnetic fields, along with a possible additional dynamo process not seen in solar-like stars. 

 During a stellar flare, there is a predictable temporal and wavelength progression of emissions; magnetic reconnection in the high corona liberates energy which goes into particle acceleration \citep{Fisher1985}. Particles trapped in a magnetic loop and those precipitating from the trap produce radio (microwave through mm wave) emission; precipitating particles produce optical and UV emission \citep{Aschwanden2002}. These energetic particles deposit their energy in the lower atmosphere, which results in plasma heating and resultant coronal X-ray emission \citep{Neupert1968}. The timescales for coronal emission can be long, on the order of hours. There can be a similarly large range for optical emission, from minutes to hours.

 There were very sparse recordings of stellar mm transients until about 2018, with main events prior to this point being enormous outbursts seen on RS CVn systems \citep{BeasleyBastian1998,BrownBrown} and one YSO flare seen at submillimeter wavelengths \citep{Mairs2019}.
 With the advent of sensitive time-domain recordings from ALMA, as well as 3rd generation CMB surveys edging closer to the Galactic Plane, there has been a wealth of transient and variable sources at mm wavelengths in the last several years, which primarily come from the stellar categories listed above. 
The main assumption is that this originates from  (gyro)-synchrotron emission from energetic particles. 
 While incoherent microwave emission is a signpost of particle acceleration, mm-wavelengths uniquely constrain the distribution of accelerated particles e.g. from optically thin measurements.

The transient detections with ACT \citep{Naess2021} and SPT \citep{Guns2021,Tandoi2024} of flaring solar-neighborhood magnetically active stars (Figure~\ref{fig:flare1}) point to the ubiquity of particle acceleration in magnetic reconnection flare events. Understanding this emerging population of mm transient events is critical for understanding the stellar-generated radiative and particle environment in which exoplanetary systems exist, which requires the necessary temporal resolution as well as multi-wavelength coverage.

\begin{figure}[h]
    \includegraphics[]{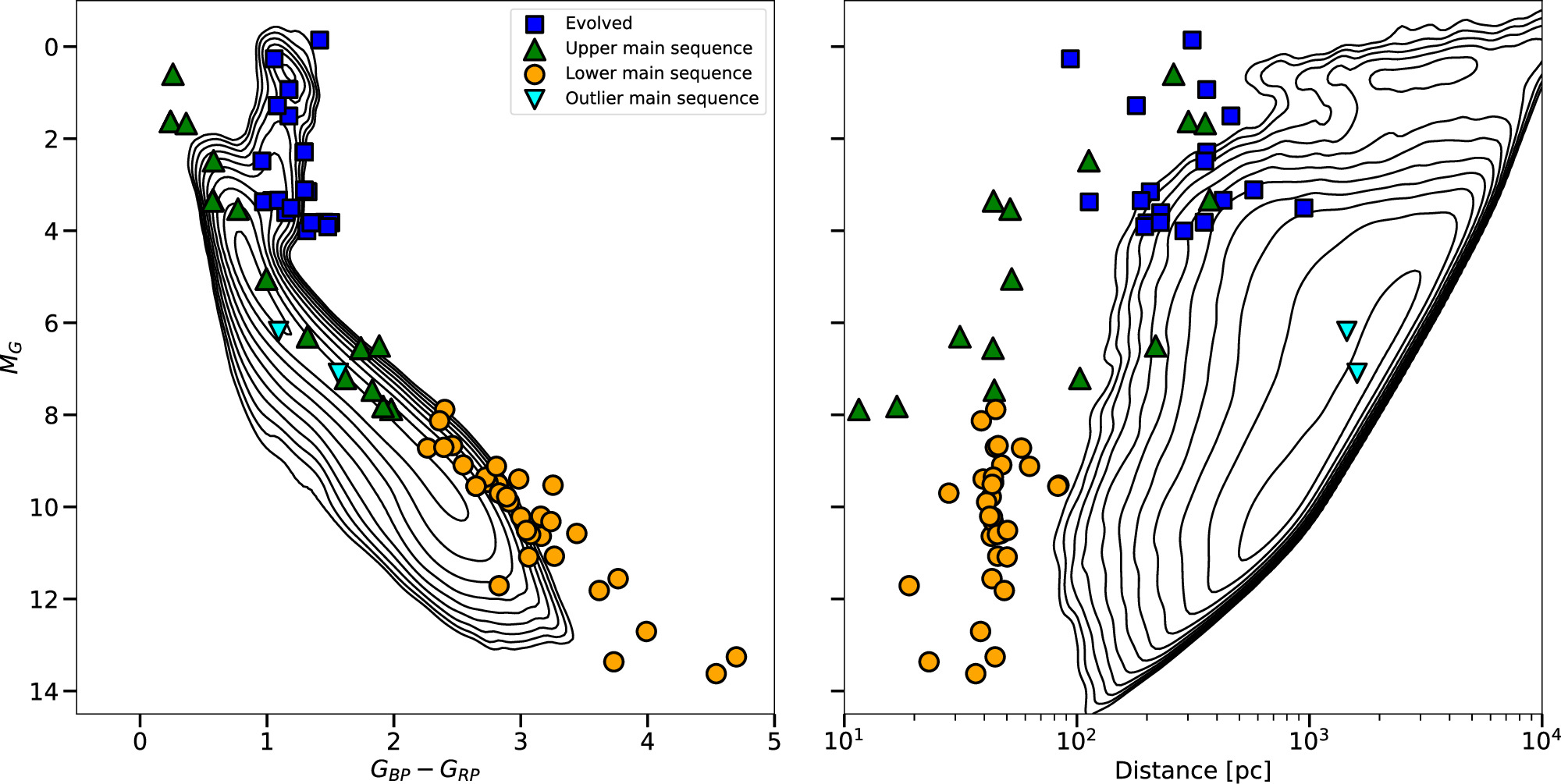}
    \caption{Figure~5 from \citet{Tandoi2024}, showing a color-magnitude diagram of stellar transients detected with the South Pole Telescope, with the absolute $G$-band magnitude plotted versus the Gaia $B_p-R_p$ color (\textit{left}), and Gaia magnitude versus distance on the \textit{right}. Object distances lie between 10 and 1000 pc.
    \label{fig:flare1}
    }
\end{figure}

Analysis of ALMA archival data along with a few targeted campaigns have detected flares from multiple nearby M stars and a handful of Sun-like stars indicating that millimeter emission is a common feature of cool star flares that has remained largely unstudied.  
Figure~\ref{fig:flare2} displays a remarkable flare from Proxima, our closest extra-solar stellar system, seen at mm wavelengths \citep{MacGregor2021} as well as at optical and far ultraviolet (FUV) wavelengths.  
As a group, these ALMA detected flares have distinctive characteristics, namely short durations ($<30$~s), falling spectral indices with frequency ($\alpha<-1.5$), and linear polarization ($|Q/I| > 0.1$) that challenge our understanding of stellar flaring mechanisms \citep{MacGregor2018,MacGregor2020,MacGregor2021,Burton2025}.
In contrast, solar flares measured at comparable wavelengths \citep{Krucker2013} are roughly $10-100\times$ less luminous and characterized by rising (positive) spectral indices ($\alpha>2$).  
If millimeter flares result from optically thin synchrotron emission, these events must be occurring in a low density environment of only modest magnetic field strength (100s--1000~G).

\begin{figure}
    \includegraphics[scale=0.9]{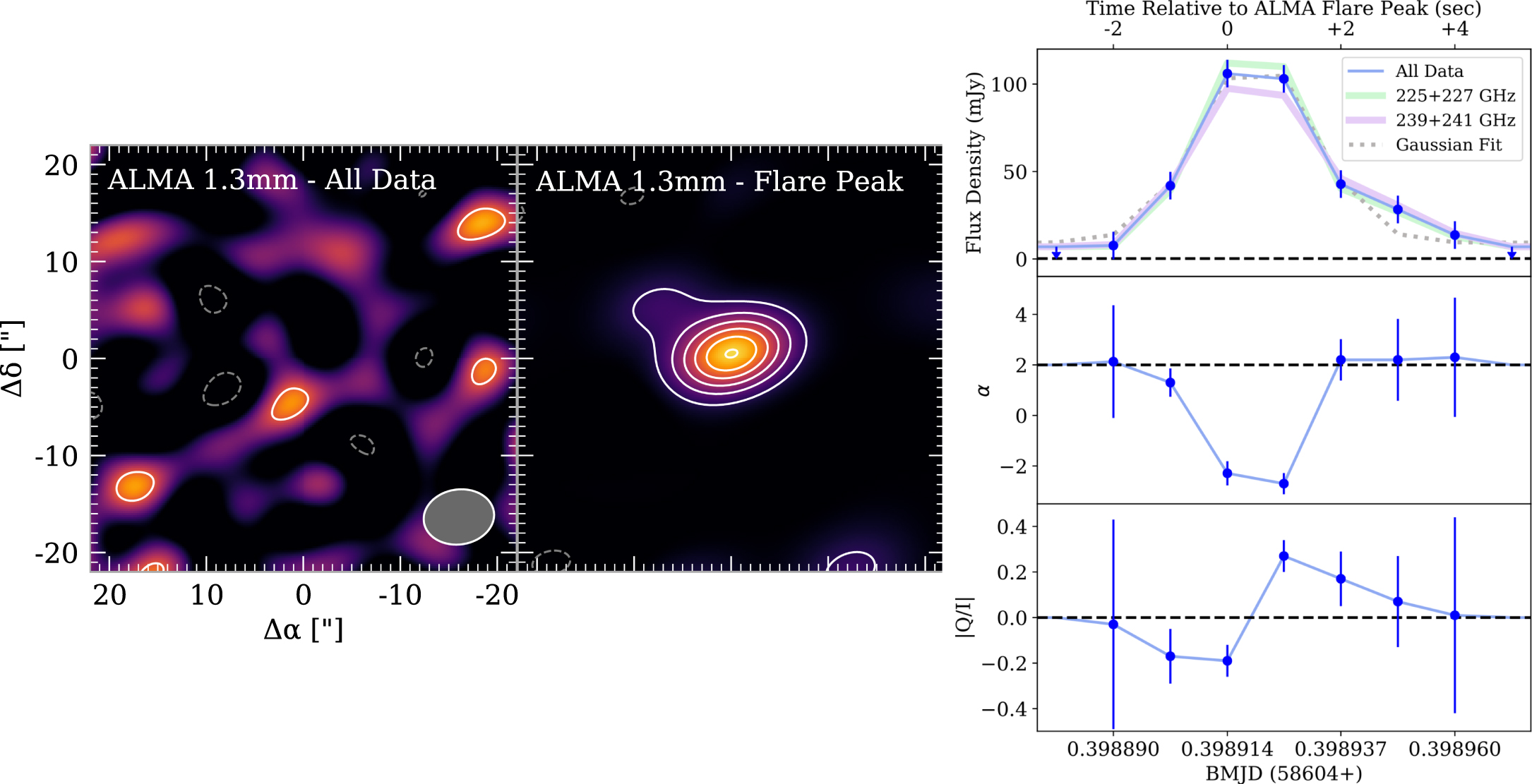}
    \caption{
    Figure~2 of \citet{MacGregor2021}, showing the clear detection of Proxima at the peak of a large flare observed with ALMA \textit{middle panel}, contrasted \textit{leftmost panel} with a map of the region containing all data.  The right 3 vertical panels detail the flux density variations \textit{(top)}, in-band spectral index variations \textit{(middle)}, and limits on circular polarization \textit{(bottom)} during the flare event.
\label{fig:flare2}}
\end{figure}

We use peak luminosities detected by SPT in \citet{Tandoi2024}, to
estimate the number of stars for which flares might be detected with CMB-S4. Using a maximum distance for detection in 10-minutes which is $\approx$4 times the noise level of daily observation, 10 mJy, and employing a 5$\sigma$ criterion for detection in that length of time, we arrive at a maximum distance d$_{\rm max}$ of $\sqrt(L_{R,peak,max}/(4\pi F_{\rm 5 \sigma})$. For mm-flaring stars identified as binary stars, the $L_{R,peak,max}$ of 5.3$\times$10$^{19}$ erg s$^{-1}$ Hz$^{-1}$ at 220 GHz and $F_{\rm 5 \sigma}=$200mJy gives a distance sensitivity of about 500 pc.  This is within a factor of 2 of distances to stellar transients spied by SPT. 
Within that distance, we expect there to be active binaries capable of producing these types of flares. Using the space density for RS CVn systems given in \citet{Favata1995} of 3.7$\times$10$^{-5}$ stars pc$^{-3}$, there are roughly 16,000 active binaries capable of producing mm flares that CMB-S4 could detect.
We can get some additional perspective from long-term monitoring at microwave frequencies done with the Green Bank Interferometer \citep{Richards2003}. The three highly magnetically active binary systems studied over the course of roughly 5 years -- Algol, HR~1099, and UX~Ari being among the most iconic active binary systems -- had 10\% of the nearly daily observations with radio luminosities exceeding 10$^{17}$ erg s$^{-1}$ Hz$^{-1}$. Targeted ALMA observations of nearby flaring stars have not exceeded radio luminosities of 10$^{14}$ 
erg s$^{-1}$ Hz$^{-1}$, but non-binary stars in \citet{Tandoi2024}
have an $L_{R,peak,max}$ of 2.9$\times$10$^{19}$ at 220 GHz, giving a 
distance sensitivity of d$_{\rm max}\approx$ 350 pc for stars undergoing extreme flaring events. The space density of 
M dwarfs is 0.08 stars pc$^{-3}$ \citep{Reid2007}, resulting in about 14 million stars potentially capable of producing flaring events detectable by CMB-S4.

The science case to study the mechanism of particle acceleration requires follow-up at other wavelength regions to understand the interrelation between particle acceleration and plasma heating and how the different stellar atmospheric layers relate in this energy release.
Because of the 
short-lived nature of these events, and the expectation that particle acceleration would happen in the initiation stages of a flare, it
is essential for achieving maximum scientific value that CMB surveys issue alerts to enable followup in a timely manner. This is necessary to understand the nature of the stellar flares and the space weather they produce around exoplanetary systems. The goal to meet this science case is to be able to produce an alert within the same time frame that it takes to process the scan. 

Alternatively, one can arrange to have facilities at other wavelengths that cover the same region as the CMB survey simultaneously.  This is likely to be possible in the optical band a substantial part of the time in the near future with the Argus Array \citep{2022PASP..134c5003L}.  It is also possible in a straightforward manner in the X-ray band using either coded aperture mask instruments that cover the softer part of the X-ray band \citep{2019arXiv190303035R,2016arXiv161006892W}, or Lobster eye optics instruments \citep{2025SCPMA..6839501Y}.

\subsection{Protoplanetary \& YSO (written by Agnes Kospal and Doug Johnstone)}

During most of their formation process, Sun-like (i.e., low-mass, $< 2 M_{\odot}$) young stars are surrounded by circumstellar matter in the form of an accretion disk and, in the earliest Class 0 and Class I phases, an envelope as well. The infalling envelope replenishes the disk, while the disk feeds material to the forming star and becomes the birthplace of planets. Envelopes deplete in a few hundred thousand years while disks persist for a few millions of years during the Class II phase \citep[e.g.,][]{Schulz2005}. While this overall evolution is slow, young stellar objects (YSOs) are known to be variable over much shorter time scales. From an observational point of view, variability is a defining characteristic of YSOs. At optical and infrared wavelengths, the part of the electromagnetic spectrum traditionally used for star formation monitoring studies, typical variability amplitudes range from the barely observable up to 5 magnitudes (factor of 1000), and typical variability timescales range from minutes to a century \citep{Fischer2023}. Physical processes driving this observed variability include stellar flaring, spot modulation, changing line-of-sight extinction, fluctuating flows of mass accretion onto the star, or even large, episodic, accretion outbursts \citep[e.g.,][]{Stelzer2015}. Most of these observed phenomena should also affect the YSO millimeter emission.

Due to the temperature gradient in the circumstellar matter, YSOs emit continuum radiation over a wide range of wavelengths. The coldest parts of the system, the outer disk and envelope (if the system is still embedded) are the main contributors to the (sub)millimeter continuum \citep[e.g.,][]{Dullemond2010}. The optically thin {\bf thermal dust emission} at millimeter wavelengths has a spectral slope of $\nu F_{\nu} \propto \lambda^{\beta + 2}$ where $\beta$ is the power law exponent of the dust opacity and it mainly depends of the size distribution of the dust grains \citep{Draine2009}. Accreting YSOs may drive collimated jets or wide opening angle outflows. When the outflowing material self-interacts or hits the surrounding envelope, material may become partially ionized from shock heating, resulting in thermal bremsstrahlung or free-free emission \citep{Ray2021}. {\bf Free-free emission from jets and outflows} has a millimeter spectral slope ranging between $-0.1$ and 2, less steep than thermal dust emission. Furthermore, young low-mass stars are magnetically very active, therefore, they may have magnetic structures on the stellar surface, between the star and the disk, or in the inner disk \citep{Feigelson1999}. When {\bf magnetic reconnection events} occur in these structures, energy is released in the form of panchromatic radiation. Stellar flares in pre-main sequence stars are more frequent and energetic than those in main-sequence stars \citep{Feinstein2020,Getman2021}. While most of this energy is released at X-ray, UV, and optical wavelengths, (gyro)synchrotron radiation from the flares contributes to the non-thermal emission in the millimeter and radio domain \citep{Salter2010,Lovell2024}. 
 
The millimeter emission components discussed above should vary with time and can therefore be probed and investigated through monitoring observations. The first dedicated long-term monitoring program of YSOs at submillimeter wavelengths was the JCMT Transient Survey \citep{Herczeg2017,Mairs2024}, which monitored $\sim$ 100 Class 0/I protostars and $\sim$1500 Class II YSOs (T Tauri stars) over more than 50 (25) epochs across 6 years at 850$\,\mu$m (450$\,\mu$m) using the SCUBA-2 instrument on the JCMT, targeting star-forming regions within 500 pc of the Sun. Discoveries from the survey include several years-long large amplitude variable Class 0/I protostars associated with order unity changes in the underlying stellar mass accretion processes \citep{Lee2020,Yoon2022,Sheehan2025}, recognition that at least a third of all deeply embedded Class 0/I protostars are varying over many-years timescales \citep{Lee2021}, and evidence that the observed sub-mm variability in these systems is due to temperature changes within the envelope in response to accretion luminosity variations from the growing central protostar \citep{Francis2022}. 

Along with monitoring the long-term accretion variability, the JCMT Transient Survey uncovered the most luminous flare ever observed from a YSO, potentially the first coronal flare (i.e., a magnetic reconnection event), discovered at millimeter wavelengths \citep{Mairs2019}. The flare was observed to decay in flux by 50\% over the course of half an hour.
Another source of millimeter flares is the pre-main sequence close eccentric binary DQ Tau, a system where the components orbit each other on an eccentric orbit every 15.8 days, allowing for dedicated monitoring. During periastron, their separation is only $8\,R_*$, therefore, their magnetospheres overlap and produce magnetic reconnection events, gyrosynchrotron emission, and consequently, millimeter variability \citep{Salter2010}. In DQ Tau, the eccentric binary also produces a time-variable accretion rate modulated at the same period as the binary orbital period, causing variable heating in the disk \citep{Kospal2018}. Such variable heating can also be observed at longer wavelengths in other (suspected binary) YSOs, such as the light echo seen in the near-infrared and the far-infrared brightness and shape of the nebula around LRLL\,51361 every 25 days \citep{Balog2014} or the quasi-regular accretion brightenings of EC\,53 every 543 days seen in the near-infrared and in the submillimeter \citep{Lee2020}. 

The most extreme accretion rate variations happen in the FU Orionis-type young eruptive stars (FUors), but these also have the longest time scales \citep{2025JKAS...58..209C}. Furthermore, these systems are rare. A study of the millimeter continuum variability in FUors provided the first evidence of variability in an FUor at 2.7\,mm \citep{Wendeborn2020}. The authors suggested that variability in free–free emission due to changes in the  jet/wind of V1735\,Cyg was a plausible explanation rather than changing irradiation from the central disk or changing dust mass due to infall. Monitoring at millimeter wavelengths across the full Galactic Plane should allow for the detection of new FUors.

In summary, a wide-field time-domain survey in the mm band such as CMB-S4 will be able to trace the various phenomena in YSOs that lead to variable millimeter emission. Eruptive variability is at least an order of magnitude more common in Class I (embedded, younger) YSOs than class II (disk-only, older) YSOs \citep{ContrerasPena2017}. Therefore, next generation CMB surveys have the potential to provide good eruptive event statistics for the earliest phases of star formation. Given a high observing cadence, more modest accretion bursts and the consequent heating events with weekly-monthly time scales will also be observable in close-by star forming regions. Averaging will improve sensitivity: 10 mJy daily rms corresponds to 3 mJy biweekly rms or 1 mJy yearly rms. Therefore, while low-mass eruptive stars may be too faint for daily images, monthly or yearly averages may reveal slowly brightening FUors for instance. Millimeter flares due to magnetic reconnection events will also be observable in close-by star forming regions. Single star flares are typically short (lasting less than a few hours), therefore an individual outlier point should indicate such an event. Recently, growing evidence has emerged for jets and outflows having non-thermal emission components \citep{Ainsworth2014}, another potentially rich discovery space for next generation CMB surveys. The arcminute resolution will be sufficient for sparser areas, but for denser star forming regions, follow-up with higher spatial resolution instruments will be important for a full understanding of millimeter transient phenomena in YSOs. Next generation CMB surveys might find an exciting set of sources worth following up with high spectral resolution to allow the study of millimeter molecular line variability as a consequence of moving snowlines due to an accretion outburst \citep{lee2019} or chemical reactions induced by powerful flares \citep{cleeves2017}.

\subsection{Classical and Recurrent Nova Eruptions (written by Laura Chomiuk and Elias Aydi)}
	A nova eruption occurs on a white dwarf star accreting from a binary companion, when the accreted surface layer becomes massive enough to reach a critical pressure and incite a thermonuclear runaway. Most or all of the accreted layer ($10^{-7}$to $10^{-3} M_\odot$) is expelled from the binary at velocities, $\sim$500 to 10,000 km/s, in a non-terminal explosion that can recur on the white dwarf on timescales of 1 to $\sim$Gyr \citep{Yaron2005, Ozdonmez2018}. Novae are critical for understanding how accreting white dwarfs gain and lose mass, and which can eventually explode as Type Ia supernovae. They also serve as nearby, common laboratories for studying diverse physical phenomena that drive more distant, exotic transients, ranging from mass loss to particle acceleration to dust formation. About 25--50 novae are believed to erupt in the Milky Way each year \citep{2022ApJ...937...64K, 2023MNRAS.523.3555Z}, but only about 10 to 15 novae are discovered with current all-sky surveys and efforts by citizen scientists. This discrepancy is suggested to be caused by interstellar dust obscuration, which hides many novae from surveys operating in the visible. 
    
	The field of novae is in the midst of a revolution! The now-routine detection of GeV gamma-ray emission from more than 25 novae by NASA’s \emph{Fermi Gamma-Ray Space Telescope} established them as a new class of Galactic particle accelerators \citep{Abdo2010, Ackermann2014, 2021ARA&A..59..391C}. This discovery underscored the previously underappreciated role of shocks during novae and affirmed novae as nearby laboratories to study shock physics. Observations across the spectrum revealed that these shocks could contribute significantly to the bolometric luminosity of novae, particularly in the visible, gamma-rays, X-rays, radio---and perhaps millimeter \citep{2020NatAs...4..776A, 2021ARA&A..59..391C}. 
    
    Novae have been studied at cm radio wavelengths for nigh on fifty years, where the emission is predominantly thermal free-free radiation from the warm photoionized ejecta \citep{1977ApJ...217..781S, 1979AJ.....84.1619H}. Radio light curves often remain bright for years following eruption, and the thermal radio emission can be modelled to estimate the ejecta mass and kinetic energy of the ejecta \citep{Seaquist_Bode_2008}. In about a quarter of cases, radio observations of novae also reveal non-thermal synchrotron emission during the first months of eruption, identified by its high brightness temperature \citep{Chomiuk2021}. This synchrotron emission traces relativistic particles accelerated in nova shocks, with the power to illuminate and resolve the sites of GeV gamma-ray production \citep{2014Natur.514..339C, Molina2026}.
    
Novae are expected to be bright and plentiful in next generation CMB surveys' observations, regularly reaching $\gtrsim$10s of mJy, and sometimes exceeding 1 Jy. Their mm light curves should peak more quickly than cm light curves, on timescales of weeks–months. A survey like CMB-S4 would be able to detect novae out to the Galactic Center, and will be able to peer through dust to reveal novae deeply embedded in the Galactic mid-plane. This should help us substantially constrain the Galactic nova rate. 

As only a few observations of novae exist at mm wavelengths to date \citep[e.g.,][]{Ivison1993, Nielbock2003}, there is much discovery space open to explore with next generation CMB survey observations. Thermal free-free emission is certainly important at mm wavelengths, but it is also possible that synchrotron emission or dust emission may contribute significantly. The first goal of millimeter nova observations will be to determine which emission mechanisms contribute to nova mm flux, and under what conditions. After that, many pathways for inquiry open up using the mm band as a key diagnostic, including an unbiased measurement of the distribution of nova ejecta masses and kinetic energies, and using CMB-S4 to trigger ALMA high-resolution imaging of the ejecta and newly formed dust. Novae will be one of the most common, brightest classes of transients visible in next generation CMB surveys, and will yield spectacular, complex, and physics-rich data sets.

\subsection{X-ray binaries (written by Alex Tetarenko and Tom Maccarone)}

Relativistic jets are launched from accreting compact objects across the mass scale. Stellar-mass compact object systems (known as X-ray binaries or XRBs) in our own Galaxy provide excellent opportunities to understand the connection between the accretion process and jet production, which are not available for their supermassive counterparts in active galactic nuclei.  XRBs contain a stellar-mass compact object (black hole or neutron star) accreting matter from a companion star, where a portion of the accreted material can be ejected in the form of a relativistic jet \citep{rem06,bah23}. The majority of XRBs are transients, cycling between periods of minimal activity into bright outbursting states. These outbursts display striking luminosity changes, reaching factors of $\sim10^7$ in the X-ray bands over timescales of months and factors of 100 in the radio bands on timescales of days \citep{tetarenkob2015,blackcat}.  During an outburst, the XRB source passes through several distinct accretion states, in which the properties of the accretion flow (geometry, mass accretion rate) and the jet (brightness, morphology, spectral, and temporal properties) can vary dramatically. As a result, monitoring observations which can track these changes are key to understanding the physical processes operating in these systems.

Beyond their rapid evolutionary timescales, XRBs possess another distinct characteristic that makes them ideal laboratories for accretion and ejection, in that XRBs are broad-band emitters. Different XRB components emit across different wavelength regimes (displaying different spectral shapes) and over different timescales, thereby allowing us to disentangle the complex physical processes operating in XRB systems. In particular, jet emission dominates at longer wavelengths (radio, millimetre, infrared; \citealt{fen01,rus06,tetarenkoa2015}), while emission from the accretion flow dominates at shorter wavelengths (UV, X-ray; \citealt{vanp1994,vanp96,d07}). This broad-band nature of XRBs necessitates multi-wavelength, multi-facility monitoring studies performed throughout different stages of an outburst to understand the relationship between the inflowing accreting matter and the outflowing jet. As such, significant effort has been put into organizing such monitoring campaigns over the last several decades. However, while the shorter wavelength facilities (e.g., X-ray [e.g., Swift, NICER, MAXI], optical [e.g., LCO]; \citealt{xbnews}) have succeeded in honing a clear, efficient, systematic approach to monitoring observations of XRBs, no such approach currently exists at the longer wavelengths (see Figure~\ref{fig:xrbs}). 

In recent years, long wavelength facilities such as MeerKAT are for the first time starting to provide consistent monitoring programs for XRBs (e.g., \citealt{caro21}), and there are concerted efforts by the community to collect multi-facility radio wavelength data of outbursting XRBs into publicly available online repositories \citep{Hughes}. However, we still lack dedicated monitoring facilities/programs in the millimetre regime (tens to hundreds of GHz). In XRBs, the millimetre regime is unique, filling in a 2-order of magnitude gap in electromagnetic coverage between the infrared and longest radio wavelengths, and isolating radiation produced by the jet from the accretion flow emission near the compact object where the jet is launched and accelerated.  Additionally, the millimetre wavelengths provide a number of observational advantages when compared to the longest radio wavelengths. In particular, XRB jets are characterized by an inverted spectrum ($\alpha\geq0, \textrm{where}\hspace{0.1cm}f_{\nu}\propto\nu^{\alpha}$; \citealt{hj88aa,corfen02,tetarenkoa2015}) in the radio/millimetre bands, leading to brighter fluxes at shorter wavelengths, and thus the millimetre bands enable sampling of fainter XRBs and a wider range of outburst states. For example, given a mildly inverted spectrum ($\alpha\sim0.2$), and a $\sim10$ mJy daily rms achievable with next generation CMB surveys, a typical XRB outburst (e.g. one at 8 kpc and reaching $5\times10^{38}$ erg/sec) should be detectable on a daily cadence for a large proportion of the outburst (e.g., Figure~\ref{fig:xrbs}). Further, XRB jet emission can be strongly polarized ($\sim 15$--$70\%$; e.g., \citealt{curran2014,blundell2018}), where the millimetre polarimetric signals are much easier to interpret compared to longer radio wavelengths (which are complicated by Faraday rotation effects) or short optical wavelengths (where signals vary too quickly to be accurately captured by current instrumentation). CMB--S4 has the capabilities to become the much-needed millimetre monitoring facility for the XRB community. To perform XRB science the main operational capabilities needed of next generation CMB surveys are the ability to perform high cadence (daily) monitoring and sample multiple millimetre bands (25--286 GHz) simultaneously.

\begin{figure}[h!]
    \centering
    \includegraphics[width=0.9\textwidth]{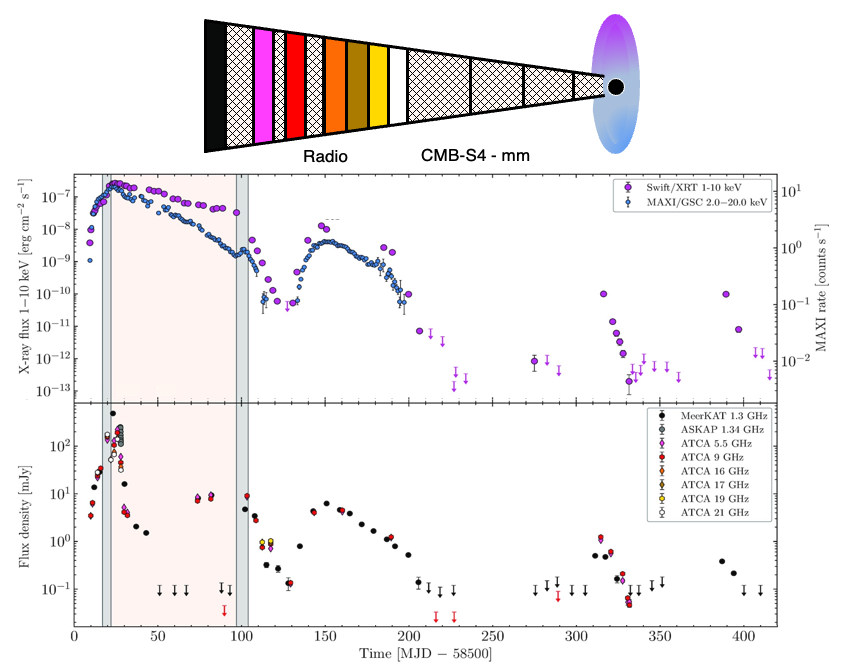}
    \caption{Illustration of X-ray binary monitoring for the recent outburst of MAXI J1348--630 \citep{caro21}. A schematic of the emission regions in an X-ray binary is shown above: long-term X-ray ({\it top}) and radio ({\it bottom}) wavelength lightcurves. X-ray wavelengths probe the inflowing matter, while radio/millimetre wavelengths probe the out flowing jet (where shorter wavelengths probe closer to the compact object). The shaded regions represent different stages of the outburst, and the physical regions from which this emission originates are colour-coded on the schematic diagram. While well-sampled X-ray monitoring during outbursts is easily obtained with facilities such as Swift/MAXI, the MeerKAT data (black points) shown here represents the best long-term radio monitoring obtained for an X-ray binary to date, and no current facility is capable of producing such data products in the millimetre. Next generation CMB surveys will be able to fill this gap in our X-ray binary monitoring capabilities. }
    \label{fig:xrbs}
\end{figure}

\subsection{Gamma-ray binaries (written by Tom Maccarone)}
An additional class of compact object binaries that can be studied in the millimeter band are the gamma-ray binaries.  A subset of the compact binaries detected in gamma-rays are X-ray binaries where the jets interact with the donor winds to produce gamma-rays, and the millimeter properties of these are likely to be in line with those of other X-ray binaries, covered above.

A separate set of gamma-ray binaries are those with radio pulsar winds that interact with massive star winds \citep{1981MNRAS.194P...1M, 2006smqw.confE..52D, 2006A&A...456..801D}.  These can be extremely bright in radio bands (e.g. hundreds of mJy, often with relatively flat radio spectra -- see e.g. \citealt{1992ApJ...395..268T, 2015A&A...580L...2Z}), and often show periodic variability.  It is likely that the samples of these in the Galaxy are not yet complete, due to the modest sensitivity of gamma-ray telescopes.  Finding more of these objects via their periodic flat spectrum millimeter variability may then allow more of them to be followed up with future gamma-ray facilities like the Cerenkov Telescope Array.  Developing a good understanding of the multi-wavelength properties of these objects may help understand the level of power, geometry and composition of pulsar winds.

\subsection{Magnetar outbursts (written by Kastubh Rajwade)}

Magnetars are energetic neutron stars with magnetic fields estimated to be at least 2 orders of magnitude larger than their radio-emitting cousins (pulsars). They are characterized by a multitude of emission features seen across the electro-magnetic spectrum. These include giant magnetar flares with energies of 10$^{46}$~ergs and outbursts that last for months to years~\citep{kaspi2017}. Outbursts are dominated bright emission at X-ray wavelengths that peaks and gradually decreases to some minimum level over a timescale of years. As a result, magnetars were always considered as a separate population of neutron stars from pulsars with a different formation channel and evolutionary pathway. This changed in 2006 when a magnetar XTE J1810-197 was detected as a pulsed radio emitter during its outburst phase, showing for the first time a connection between magnetars and pulsars~\citep{camilo2006}. Since then, 6 magnetars have been detected as coherent radio emitters~\citep{olausen2014}. 

A key feature of the radio emission in magnetars is it exhibits a flat spectral index, unlike pulsars that show very steep spectral slopes in their flux densities~\citep{champion2020}. This enables astronomers to study magnetars at the highest radio frequencies all the way up to the sub-mm regime. This attribute provides valuable insight into the unknown radio emission mechanism in a parameter space that has been scarcely probed by previous observations. 

There are only a handful of radio pulsars that have been detected at frequencies $>$ 20~GHz~\citep{torne2022}. Existing theories of coherent radio emission suggest that high frequencies, the particles responsible for the emission start losing coherence at low emission altitudes, i.e. there is a critical particle density and field strength beyond which the emission is fully coherent~\citep{beloborodov2007}. This manifests as a decrease in brightness of radio flux. Magnetars provide us with an opportunity to probe this transition by the virtue of their bright sub-mm radio emission during their active phase, thus directly providing insights into the elusive radio emission mechanism.

The CMB-S4 experiment would have been ideally suited to conduct magnetar science, and Simons Observatory will still enable substantial advances. The large mm to sub-mm frequency coverage, high time resolution data recording capability and high sensitivity are crucial technical requirements to maximize scientific return. 



\subsection{Cataclysmic Variables and related objects (written by Craig Heinke, Margaret Ridder, Ingrid Pelisoli, Retha Pretorius, Tom Maccarone)}

Cataclysmic variables are white dwarfs accreting mass from a low-mass companion star through Roche-lobe overflow. As the most numerous class of accreting system, and hence the one with the nearest members, they are excellent laboratories for understanding how accretion works. 
A few dozen cataclysmic variables have now been detected at cm wavelengths.  These include ``dwarf novae", systems with relatively low mass transfer rates, that experience periods of increased accretion termed ``outbursts". SS Cygni is the prototype for the class, experiencing frequent outbursts a few weeks long, which regularly show 4--10~GHz radio emission peaking near 1~mJy \citep[e.g.][]{2008Sci...320.1318K,2016MNRAS.460.3720R}. This emission shows a fairly flat radio spectrum up to 10~GHz, and is believed to be synchrotron emission produced by a jet. 
However, 14--17~GHz monitoring of SS Cygni has revealed short-timescale (10-minute long) flares, reaching up to 20~mJy. The brightest flare showed a positive spectral index $\alpha$=1.4$\pm0.2$ at its peak (where $F_{\nu}\propto \nu^{\alpha}$), followed by steepening as it decayed \citep{2017MNRAS.467L..31M}. This behaviour suggests an expanding blob of initially optically thick ejecta, which in its first few minutes puts the majority of its energy into frequencies above 20 GHz. It is not clear what causes this radio flaring behaviour, but the kinetic energy put into the flare seems to have been $>$~1~\% of the total radiative output from accretion
\citep{2019MNRAS.490L..76F}. Observations of such flares at higher frequencies, which could be possible with CMB-S4 (asssuming a 10~mJy detection limit), would enable more accurate measurements of the total energy released in the flare, helping to constrain the origin of these events. 

Unusual bright radio flares have also been seen for  nearby magnetic cataclysmic variables. AM~Her and V834~Cen are nearby (88~pc, and 112~pc) well-studied ``polars", where the accretion flow is channeled by the white dwarf's magnetic field to go directly to the white dwarf poles, rather than forming an accretion disk. AM Her has been detected repeatedly at 0.5--1~mJy at 4.9~GHz (e.g. \citealt{2007ApJ...660..662M}), but was seen in a bright flare to 9.7~mJy. This flare was 100~\% circularly polarized, suggesting that it was produced by a coherent process, such as electron cyclotron maser emission or plasma emission, near the secondary star 
\citep{1987Ap&SS.130...53C}. V834~Cen was also observed to show one flare at 8.4~GHz, up to 13.7~mJy \citep{1988MNRAS.231..319W}, though without a polarization measurement. If these flares originate from the secondary stars, it would be of interest to determine if the flaring is typical of stars with similar rotation rates, or is enhanced due to magnetic interaction with the (magnetic) white dwarf. 
Identification of cataclysmic variable flares using CMB-S4, possible during general mapping, would constrain their rates and origins.


The above examples include bright, flaring emission at low frequencies in comparison to the CMB-S4 range, and while this may also occur at higher frequencies, it is unclear whether the quiescent emission would be detectable. Flat-spectrum gyrosynchrotron emission has been detected in the pre-CV QS Vir at a level of $\sim$0.5~mJy, where it appears to be generated in the donor star \citep{ridder2025}. This would be below the detection threshold of CMB-S4. If this is a common feature among CVs, then most quiescent emission may be undetectable, especially when considering the large distance to most CVs. Because the observations of QS Vir were conducted from 2--12~GHz, it is unknown if the high-frequency cutoff in the gyrosynchrotron spectrum is below 25~GHz (the lowest frequency band for S4) or if indeed it rises to a detectable level. However, AM Her, V834 Cen, and QS Vir seem to share the same flaring characteristics as isolated M dwarf flare stars, at least in the low GHz range. Thus, we tentatively predict similar behavior to be observable in the millimeter range as described in Section \ref{stellar-flares} for nearby CVs where the radio emission originates from the companion star. 
 

In addition to accreting systems, two classes of non-accreting white dwarf binaries have been detected at long wavelengths: binary white dwarf pulsars and magnetic propellers. They are believed to be evolutionarily connected to cataclysmic variables \citep{2021NatAs...5..648S}, though only a handful of such sources are known, making it difficult to validate proposed models. Next generation CMB surveys have the potential to discover more of these systems, shedding light onto their origin.

The confirmed binary white dwarf pulsars are AR Scorpii \cite[AR Sco,][]{2016Natur.537..374M}, J191213.72-441045.1 \cite[J1912-4410,][]{2023NatAs...7..931P} and SDSS J230641.47+244055.8 \citep{CastroSegura2025}, with the first two having confirmed detections at long wavelengths. These systems are white dwarfs with M-dwarf companions in relatively compact orbits ($\sim 4$~hours) where the M-dwarf is expected to be near Roche-lobe filling, yet the lack of flickering in their light curves and relatively low X-ray luminosity \cite[$<10^{31}$~erg/s, e.g][]{2023A&A...674L...9S} suggest that there is no steady accretion onto the white dwarf. Their most remarkable characteristic is that they show periodic pulsed emission on the white dwarf spin (or spin-orbit beat) period, which is of the order of a few minutes. The pulses have been detected from X-ray to radio wavelengths. AR Sco has been detected at 220 and 345 GHz at about 100 mJy \citep{2025ApJ...986...78B}. J1912-4410 shows similar flux levels to AR Sco in the radio \cite[$\sim 10$~mJy,][]{2023NatAs...7..931P}, but notably it appears to occasionally brighten by more than a factor of ten [Meintjes et al. in prep.]. Its spectral index is poorly constrained \cite[varying from $-$4.4 to 0.8 between pulses, with a median of $-$3,][]{2023NatAs...7..931P}, therefore detection at the CMB-S4/SO bands is uncertain. Even if this type of system cannot be immediately detected, their characteristic periodicities (minutes for the spin, a few hours for the orbit) could be used to identify them throughout the span of the survey through Fourier analyses searches.
 
The emission mechanism for binary white dwarf pulsars is not fully understood, but it is believed to result from interaction between the white dwarf and its companion, either through magnetic reconnection producing synchrotron emission \cite[e.g][]{2017ApJ...835..150K,2019ApJ...872...67G}, and/or through electron-cyclotron maser from the white dwarf polar region \citep{2024MNRAS.527.3826P}. The required white dwarf magnetic field varies by around an order of magnitude depending on the proposed scenario. Next generation CMB survey observations might be able to differentiate between these scenarios by revealing the level of smearing of observed pulses in a region dominated by non-thermal emission. The smearing depends on the cooling time of the radiating electrons, which in turn depends on the strength of the magnetic field of the white dwarf.

White dwarfs in ``propeller'' states, may also be strong emitters in the millimeter band.  Propeller states are those in which an accretion flow toward a compact object is rotating more slowly than a magnetized accretor at the Alfven radius of the accretor.  Magnetic pressure then ejects the material from the accretion disk in an energetic wind (e.g. \citealt{1994PASP..106..209P}).  The object AE~Aqr shows an inverted radio spectrum that reaches about 50 mJy at 240 GHz \citep{1993ApJ...406..692A} at a distance of 91~pc.  Similar objects at larger distances would likely go unnoticed in most radio surveys, but could pop out in millimeter surveys.  On the other hand, the more recently discovered propeller system, LAMOST~J024048.51+195226.9, shows a $\nu^{-0.7}$ radio spectrum \citep{2021MNRAS.503.3692P, 2022AJ....163...58B}, and sources like it would be detectable in millimeter surveys only if quite obvious in radio surveys.  This highlights the need for bigger surveys to find and characterize such objects, and determine on which parameters the properties of the radio emission region depend.

Finally, very recently, the South Pole Telescope identified some new, unusual transient activity from two accreting white dwarfs \citep{2026ApJ...997..133W}.  In surveys of the Galactic Center region, two objects showed strong day-timescale flaring at about 80 mJy peak flux density.  Both are accreting white dwarfs with relatively long orbital periods, already known from X-ray surveys \citep{2011ApJS..194...18J,2020MNRAS.492.4344S, 2020ATel13648....1H, 2021CoSka..51..103M}.  These flares are most readily explained as magnetic reconnections in the accretion disk of the binaries, and most likely were seen in these sources because of the combination of being relatively nearby and long-period relative to other accretion disks in the survey region \citep{2026ApJ...997..133W}.  Increased surveys of the Galactic Plane are likely to turn up many more such events, in a wider variety of systems.

\subsection{Stellar mergers and common envelopes (written by Paul Ricker)}

Common envelopes refer to a relatively short-lived phase in the evolution of some interacting binary stars in which the envelope of the donor star extends beyond the outer Lagrange point, filling both the donor's and accretor's Roche lobes and expelling mass and angular momentum from the system \citep{Ivanova.etal2020}. The phase was proposed by \citep{Paczynski1976} as a mechanism for achieving the short orbital periods of cataclysmic variable systems. As angular momentum is lost from a common-envelope binary, the stellar cores spiral together, releasing gravitational potential energy that helps to eject envelope material. The end result of this inspiral may be a stable binary at a much shorter orbital period or a merger of the two cores. Although mergers can also occur in a more direct fashion in high-density stellar environments \citep{Hills.Day1976} or as a consequence of interactions in multiple-star systems \citep{Toonen.etal2022}, here we consider only mergers that occur as the result of ``failed'' common envelopes.

Common envelopes develop through a sequence of phases \citep{Podsiadlowski2001}. In the lead-up to the event, a period of stable mass transfer occurs, eventually filling the accretor's Roche lobe and tipping over into instability. This ``loss of stability'' phase may require hundreds or thousands of orbits (decades to centuries). With the onset of instability, mass transfer occurs on a dynamical timescale, becoming nonconservative and forcing the accretor to plunge into the donor's envelope. During this ``plunge-in'' phase, which may require at most 1-2 orbits (a year or less), most of the system's angular momentum is lost. The inspiralling accretor drives spiral shocks that transfer this angular momentum to the envelope material. In cases that lead to prompt mergers, the envelope is mostly or entirely retained, while in cases that produce close binaries, it is ejected. It is also possible for the ejected envelope to remain as a circumbinary disk \citep{2011MNRAS.tmp.1344K}. In the final ``slow spiral-in'' phase, the orbit of the stellar cores becomes nearly circular, and energy loss to the expanding envelope takes place on a much longer timescale (perhaps thousands of years). A delayed dynamical instability may eventually occur \citep{Hjellming.Webbink1987}. The final fate and orbital period can depend strongly on this last phase, particularly in the presence of a circumbinary disk.

Despite fifty years of progress in the study of common envelopes, a number of basic questions remain unresolved. The intrinsically three-dimensional character of the problem, combined with a very wide range of length and time scales and a variety of binary starting points, makes the problem challenging from a theoretical standpoint. From an observational standpoint, the short duration and relative rarity of common envelope events present difficulties. Most fundamentally, we seek to understand which systems undergo common envelope evolution rather than stable mass transfer, and of those systems that do, which ones end as stable binaries and which as mergers. To understand the role of common envelopes in specific binary evolution channels, such as channels that lead to neutron star mergers, we must also determine the final orbital periods of those systems that do end as close binaries.

From studies of mass transfer stability \citep[e.g.,][]{Temmink.etal2023}, we expect most systems entering a common envelope phase to contain a giant or supergiant donor with a convective envelope. On energetic grounds, accretors must have masses within a factor of a few of the donor's mass to successfully eject the envelope and survive as a close binary \citep{Tutukov.Yungelson1979a}. Large mass ratios (such as when a planet is ingested by a star) and more compact convective envelopes (as with main sequence donors) are more likely to produce mergers.

The plunge-in phase is expected to produce a bright optical/IR transient with a rise time of weeks to months. As the envelope expands, it cools, and hydrogen or helium recombination energy release may help to power the transient. The system remains optically thick for some time, and the cooling photosphere causes the system to redden. Considerable dust formation is likely. It may be difficult observationally to ascertain whether the system has survived as a close binary until well after the event.

While photospheric emission will be mostly optical and infrared, as the envelope expands and the photosphere retreats we may expect to see lines at (sub)millimeter wavelengths from molecules formed in the ejecta. These may be visible for years following a common envelope event and could be used as diagnostics in a number of ways. High-resolution imaging can show the ejection pattern and indicate whether the outflow is bipolar or equatorially concentrated. The amount of envelope gas ejected and its kinetic energy distribution can be determined; the latter can be used to constrain the kinetic efficiency of ejection. Because envelope material is removed from deep within the donor star, the chemical composition can also be used to constrain the evolutionary state of the progenitor system.

The class of observed transients known variously as luminous red novae \citep[LRNe;][]{Kasliwal2012} or intermediate-luminosity optical transients \citep[ILOTs;][]{Berger.etal2009,Soker.Kashi2012} most resembles the expected behavior of common envelope events. As the names suggest, these events have luminosities intermediate between classical novae and supernovae ($\sim 10^6-10^7L_\odot$) and quickly redden, reaching effective temperatures of $\sim 2000-3000$~K. They have characteristic timescales of a few months to a year. About ten LRNe are known in the Milky Way and nearby galaxies from existing transient surveys \citep{Pastorello.etal2019}, consistent with a rate of common envelope events of $\sim 2$ LRNe per decade per galaxy \citep{Kochanek.etal2014a,Howitt.etal2020,Karambelkar.etal2023}, though given their dusty character it is possible the true rate could be higher.

One of the best-studied LRNe, V1309 Sco, was a transient that reached a peak luminosity of $3\times10^4L_\odot$ in 2008 \citep{2008IAUC.8972....1N}. The progenitor of V1309 Sco was observed previously by OGLE \citep{Udalski2003}; it was most likely a binary consisting of two K-type subgiants with masses of $0.5-0.9M_\odot$ and $1.1-1.3M_\odot$ with an orbital period of 1.4 days \citep{Stepien2011,Tylenda.etal2011,Pejcha2014}. Light curve variations were consistent with a rapidly declining orbital period leading up to peak brightness. Evidence for a binary disappeared just before peak brightness, though dust formation beginning two years later has obscured the remnant \citep{Nicholls.etal2013,McCollum.etal2014}.

V1309 Sco and the LRNe V838 Mon and V4332 Sgr, as well as the remnant CK Vul (which is thought to have been formed from a merger of a white dwarf with a star -- \citet{2024A&A...685A..49T}), have been observed with ALMA, SMA, and APEX. In each case, imaging shows the presence of bipolar outflows in CO and SiO emission \citep{Kaminski.etal2018,Eyres.etal2018,Kaminski.etal2021,Steinmetz.etal2024}. The presence of CrO in V1309 Sco and V4332 Sgr suggests unusual chemistry \citep{Kaminski.etal2015a,Tylenda.etal2015}. Evidence for radioactive ${}^{26}$AlF is seen in CK Vul \citep{Kaminski.etal2018a}, indicating that at least one of the progenitor stars was a solar-mass or greater star that had reached the asymptotic giant branch, since ${}^{26}$Al forms from proton capture onto ${}^{25}$Mg in the helium shells of TP-AGB stars.

Because of its $\gtrsim 1'$ beam size, CMB-S4 would have seen common envelope events as point sources, and the same will be true for SO; even the bipolar remnant in CK Vul, which underwent its outburst in 1670 and is $\sim 3$~kpc away, is only $\sim 70''$ along its longer axis \citep{Kaminski.etal2021}.  Relative to ALMA and SMA, then, next generation CMB surveys will be most useful for ensuring that all flux is captured, while the higher angular resolution arrays can be used to make images. 
However, if an event is detected and localized in the optical/IR, it might be possible to follow the time evolution of the integrated emission for the combination of molecular lines and continuum using CMB surveys. For example, the CO~(2-1) line flux for V838 Mon, about 6~kpc away, was about 20~Jy~km~s$^{-1}$ at fifteen years post-outburst, with an estimated emission region size of 200~mas based on the expansion velocity \citep{Kaminski.etal2018}. If this is typical, CMB surveys could be used to study the time evolution of common envelope molecular lines within our Galaxy.  Exactly how well the lines and continuum can be separated will depend on the exact choice of filters around the CO lines, and on whether the CO emission is substantially brighter in the earlier phases of the merger events. 

The object which has been shown to be bright enough in continuum for facilities like CMB-S4 is V838~Mon.  Its continuum flux density was found to be about 2.5 mJy at 225 GHz \citep{2021A&A...655A..32K}, when observed in 2019, about 17 years after the merger occurred.  In general, the ALMA observations of stellar mergers have taken place long after the merger events, with V4332~Sco observed 32 years after the merger and V1309~Sco observed 7 years later \citep{Kaminski.etal2018}.  It may be, then, that if observed closer to the time of merger that the millimeter emission could be dramatically brighter than what has been seen so far.  Given that the stellar mergers have often taken time to attract attention after the merger occurred, CMB facilities may play an important role in identifying them as unusual transients worthy of special follow-up.

\subsection{Other Galactic source (written mostly by Craig Heinke)}

There are likely to be other types of variable millimeter sources in our Galaxy, not yet identified, that will be seen with next generation CMB surveys.  For instance, there is a population of quite bright, variable cm-wavelength radio sources in our Galaxy, whose nature is not yet identified.  \citet{2010AJ....140..157B} identified 39 bright (1-100 mJy) variable radio sources at $\sim$5 GHz, in the first quadrant of the Galactic Plane. 
These sources are more variable than extragalactic sources, concentrated towards the Galactic Plane and Galactic Center, and many have flat or inverted radio spectra (suggesting they are also bright at higher frequencies). Seven of these 39 are associated with MIPSGAL infrared sources, and four are detected in the Bolocam Galactic Plane Survey at 1.1 mm \citep{2011ApJS..192....4A}, suggesting an association with star formation, though this is not proved.    \citet{2022MNRAS.517.5810A} were able to measure nonzero proper motions for four of these sources using the VLBA, proving that they are Galactic. The majority of these sources do not yet have counterparts at other wavelengths, and their nature remains unknown, although some do show steep spectrum suggested that they may be scintillating pulsars. 

More generally, the opening of a new window may lead to unexpected discoveries.  At least one identified transient millmeter source has been seen in the Galactic Center region with ALMA, which has a very small field of view \citep{2024ApJ...968L..11G}, as well.  Recently, \citet{2026arXiv260821320M} have discovered a bright highly variable source in the VLASS data, which shows some similarities with the edge-on X-ray binary SS~433, but which we note is also potentially consistent with a luminous blue variable outburst.

\section{Declaration}
This work has come out of the CMB-S4 Sources and Transients working group.  The co-leads for the group over the time of the work have been the lead author, along with Tarraneh Eftekhari, Anna Ho and Joaquin Vieira, and have been responsible for recruiting the authors of the subsections.  The lead author edited all sections and wrote the abstract and the introductions to the sections.  Other major contributors are named in the subsections they wrote, while the rest of the authors participated in the working group, aiding brainstorming efforts and reviewed the text before completion.

\section{Acknowledgments}
This work was also supported by the NKFIH NKKP grant ADVANCED 149943, which has been implemented with the support provided by the Ministry of Culture and Innovation of Hungary from the National Research, Development and Innovation Fund, financed under the NKKP ADVANCED funding scheme. Basic research at the U.S. Naval Research Laboratory (NRL) is supported by 6.1 Base funding. D.J. is supported by NRC Canada and by an NSERC Discovery Grant.
 
\bibliographystyle{plainnat}
\bibliography{cmb-s4}
\end{document}